\documentclass[10pt,twocolumn]{article}
\usepackage[T1]{fontenc}
\usepackage[utf8]{inputenc}
\usepackage[letterpaper,margin=0.85in,columnsep=0.28in]{geometry}
\usepackage{newtxtext}
\usepackage{amsmath}
\usepackage{amsthm}
\usepackage{newtxmath}

\usepackage{microtype}
\usepackage{graphicx}
\usepackage{float}
\usepackage{booktabs}
\usepackage{array}
\usepackage[font=small,labelfont=bf]{caption}
\usepackage{natbib}
\usepackage[hyphens]{url}
\usepackage{xcolor}
\usepackage[colorlinks=true,allcolors=blue!45!black]{hyperref}

\let\cite\citep
\makeatletter
\renewcommand\section{\@startsection{section}{1}{\z@}{-2.6ex plus -.6ex minus -.2ex}{1.2ex plus .2ex}{\large\bfseries}}
\renewcommand\subsection{\@startsection{subsection}{2}{\z@}{-2.2ex plus -.5ex minus -.2ex}{.8ex plus .2ex}{\normalsize\bfseries}}
\renewcommand\paragraph{\@startsection{paragraph}{4}{\z@}{1.4ex plus .4ex minus .2ex}{-.8em}{\normalsize\bfseries}}
\makeatother

\newtheorem{assumption}{Assumption}
\newtheorem{proposition}{Proposition}
\newtheorem{corollary}{Corollary}

\title{\vspace{-2em}\textbf{Joint Hiddenness in Risk-Weighted Compute Permit Enforcement}}
\author{%
Arjhun Swaminathan\thanks{Equal contribution.}\;\,\thanks{Corresponding author: arjhun.swaminathan@uni-tuebingen.de. Currently an independent researcher; most of this work was done while at the University of T\"ubingen.}\;\,\textsuperscript{1}\qquad
Alex Kreischer\footnotemark[1]\;\,\textsuperscript{2}\qquad
Justin Szczepaniak\footnotemark[1]\;\,\textsuperscript{2}\qquad
Joel Naoki Christoph\textsuperscript{3}\\[6pt]
\normalsize \textsuperscript{1}University of T\"ubingen\qquad \textsuperscript{2}Independent Researcher\qquad \textsuperscript{3}FernUniversit\"at in Hagen}
\date{}

\hypersetup{pdftitle={Joint Hiddenness in Risk-Weighted Compute Permit Enforcement},pdfauthor={Arjhun Swaminathan, Alex Kreischer, Justin Szczepaniak, Joel Naoki Christoph}}

\begin{document}
\maketitle

\begin{abstract}
Compute thresholds are central to emerging AI regulations, yet training compute is largely estimated by the developers themselves. Risk-weighted compute permits are a proposed regulatory instrument modelled after emissions permits, in which a developer has to retire permits for each training run, and the number is determined by both the compute used and the evaluated risk of the model trained. However, the enforcement of such permits when developers can conceal both quantities remains underexplored. In this work, we model developers who strategically conceal compute, manipulate risk evaluations, or do both, and a regulator who sets an audit rate to disincentivise them from doing so. We derive the exact condition under which non-compliance is never profitable, along with a sufficient condition for a regulator who does not know how developers conceal compute or risk. We further show that capped fines, such as those in the EU AI Act, can limit deterrence to the point where no audit rate removes the incentive to cheat, if audits rarely recover both quantities and concealment is cheap. We also simulate the model and find that audit rates which deter each method of concealment separately can fail against a developer who conceals both quantities. These results indicate that audits for risk-weighted regulation need to be designed against joint concealment rather than individual concealment.

\end{abstract}

\section{Introduction}
\label{sec:introduction}

Under the EU AI Act, a general-purpose AI model trained with more than $10^{25}$ floating-point operations (FLOP) is presumed to have high-impact capabilities, which classifies it as a general-purpose AI model with systemic risk \cite{euaiact2024}. California uses a threshold of $10^{26}$ FLOP \cite{casb53}, as does a New York law that takes effect on 1 January 2027 \cite{nyraise2026}. Training compute has thereby become a central quantity in AI regulation, and the resulting rules depend to a large extent on what developers report. Under the EU AI Act, for instance, providers have to inform the Commission within two weeks if the threshold is met \cite{euaiact2024}, and the guidelines of the Commission, which are not binding, ask them to estimate their training compute themselves, with an error margin of up to 30 percent \cite{ec2025gpai}.

Compute governance is a practical approach, since compute is physical, its supply chain is highly concentrated \cite{sastry2024computing}, and it is measurable early in the model lifecycle \cite{heim2024thresholds}. Several methods are being developed to verify it. Many of them rely on something reported by the developer, for example chip logs or declared training runs \cite{shavit2023does,baker2025verifying}, while other methods rely on sources such as satellite images of data centres \cite{epoch2025datacenters}, which do not require the cooperation of the developer. The purpose of compute governance, however, is primarily safety, and compute alone does not fully capture the risks posed by a model. Training runs of similar scale may produce systems with different capabilities, different deployment contexts and different harms \cite{heim2024thresholds,hooker2024limitations}. This motivates combining compute with a measure of risk.

One way of governing compute, proposed in earlier work \cite{christoph2025risk}, is borrowed from climate policy, where emissions are regulated through tradable permits \cite{cramton2002tradeable}. Each permit allows a company to emit a fixed amount, and the company has to surrender enough permits to cover the emissions it produces. Since permits can be traded, companies able to reduce emissions cheaply do so while the others buy permits, which keeps the total cost low \cite{montgomery1972markets}. Permits have also been used at scale: the US market for sulphur dioxide allowances performed well \cite{schmalensee2013so2}, and in the EU Emissions Trading System, an accredited verifier checks the report of each operator, with a penalty of 100 Euro, adjusted for inflation, for each tonne of excess emissions \cite{ec2026ets}. Current proposals for AI compute governance include a global compute cap \cite{miotti2023international} and tradable allowances for the compute used in deployment \cite{bornstein2026ai}, while strict but limited liability with mandatory insurance has been proposed for catastrophic losses from frontier AI models \cite{trout2024liability}. Permits for training compute, and in particular their enforcement, have received less attention so far.

As discussed earlier, compute alone does not determine the risk posed by a model. Weighting by risk is already common in banking regulation, where capital requirements depend on the risk of the assets a bank holds. When requirements depended on the banks' own risk models, banks in Germany systematically underestimated risk \cite{behn2022limits}, and risk weights have been found to fall once such models are approved, in a way that is consistent with manipulation \cite{mariathasan2014basel}. Given that developers are expected to report their own compute, one could expect similar behaviour from them. In this paper, we therefore extend the model of risk-weighted compute permits \cite{christoph2025risk}, in which an audit reveals the compute used exactly, to audits that can miss concealed compute, concealed risk, or both. For each training run, a developer has to retire as many permits as the product of the compute used and the risk multiplier of the model. Both quantities can be misreported, and either may stay hidden even after an audit.

Since thorough audits are costly, regulators have to decide how often to audit. We build a simple economic model with a fixed permit price and a uniform audit rate. Developers behave adversarially and choose the strategy that profits them the most, and we derive conditions on the permit price and the audit rate under which they have no incentive to cheat. If the penalty is high enough, audits can be infrequent and still deter, since getting caught once might be sufficient to negate the profit made by under-retiring permits.

Developers may under-retire permits because they have used more compute than they are willing to admit, or because, due to different pressures and incentives, they release a risky model as low risk in the hope that no audit takes place. A training run can be made to look like it used less compute than it actually did, through methods such as distributed training, splitting a cluster into sites below a monitoring threshold, or withholding logs \cite{shavit2023does,rahman2026distributed}. A risky model, meanwhile, can be made to look safe through strategic underperformance under test conditions \cite{van2025ai,tice2026noise}, benchmark overfitting or selective disclosure. We call these two ways of hiding the \emph{compute channel} and the \emph{evaluation channel}, respectively. An audit may be able to detect both, only one, or neither, and hence its effect depends on what it actually recovers. Our model also accounts for honest mistakes, where an evaluation does not catch a risky model, and for audits that fail to correct such a mistake or wrongly reverse a correct result.

Our main contributions are as follows:
\begin{itemize}
\item We derive the exact condition under which no deviation from compliance is profitable when compute and risk can both be concealed, with any statistical dependence between the two (Proposition~\ref{prop:exact-deterrence}).
\item We derive a simpler sufficient condition for a regulator who does not know how developers conceal, which requires only a lower bound on the probability that an audit recovers both compute and risk (Corollary~\ref{cor:sufficient-deterrence}).
\item We show that under capped fines, such as those in the EU AI Act \cite{euaiact2024}, no audit rate deters non-compliance if audits rarely recover both quantities and concealment is cheap relative to the cost of the permits withheld (Corollary~\ref{cor:capped-penalty}).
\end{itemize}

We support these theoretical contributions with two numerical studies and report further observations in the appendix. In our first study, we model a developer who always takes the most profitable route to cheat, and we show that an audit rate that is sufficient to deter each channel on its own may be too low against a developer who conceals through both. In our second study, we model developers who act on inaccurate estimates of the audit rate and of how well their concealment works, which is more realistic, and find that compliance still drops when a second channel is available. Under independence, and with separate errors for each channel, most of this drop comes from having two options to choose from, and the rest from concealing both at once.

Taken together, both our theoretical and numerical results show that audit rates derived for compute and risk separately can underestimate how much auditing is actually needed. Hence, enforcing risk-weighted permits requires audits that are designed for both channels jointly.

\section{Related Work}
\label{sec:related-work}

\paragraph{Enforcing emissions trading.}
Permits have been used in environmental policy for a long time, and so the question of how to enforce them is not new. For example, in an emissions market, a firm is required to hold a permit for every unit it emits, and it can save the cost of permits by emitting more than it holds permits for, as long as this is not detected. Early theoretical work has shown how such markets may perform when some firms act this way \citep{malik1990markets,keeler1991noncompliant}, and that, depending on the shape of the penalty, a permit market may even lead to more pollution than a fixed emission standard \citep{keeler1991noncompliant}. Further work has studied how a regulator with a limited budget might divide its monitoring among different firms \citep{stranlund1999endogenous}, and how such programmes can be enforced in practice \citep{stranlund2002enforcing}. In laboratory experiments, it has been shown that stricter enforcement reduces violations, but it also leads to increased permit prices, which offset part of the effect \citep{murphy2006direct}. The quality of the audits matters as well. In a field experiment in India, for instance, auditors who were chosen and paid by the plants that they audited often reported emissions just below the legal limit. Once their incentives were changed, they reported more truthfully, and the plants polluted less \citep{duflo2013truth}. Compute permits face the same problem, since what a developer owes depends on what it reports itself. An emissions permit, however, depends only on one reported quantity, whereas a risk-weighted compute permit depends on two, compute and risk, and each of them can be misreported separately or simultaneously.

\paragraph{Imperfect audits.}
To understand how audits may deter misreporting, consider a taxpayer who declares less income than they earned. They save the tax amount on the undeclared part, but risk an audit and hence a penalty. Evading is worthwhile only if the expected saving exceeds the expected penalty. This is the reasoning that underlies the classical models of crime and tax evasion \citep{becker1968crime,allingham1972income}, and a large literature builds on it to study how audits should be designed when they are costly \citep{townsend1979optimal,reinganum1985income,border1987samurai,mookherjee1989optimal}. Most of these models assume that an audit reveals the truth. In practice, an audit can fail to detect what was hidden \citep{snow2005tax}, and offenders can spend resources on not being caught \citep{malik1990avoidance}. We model both.

Deterring evasion becomes much harder when there is more than one way to cheat. In US tax audit data, when enforcement targets only one mode of tax evasion, compliance improves in that mode, but declines in the other \citep{martinezvazquez2005multiple}. Importers, similarly, evade tariffs both by under-reporting the value of goods and by declaring them in a category with a lower tax \citep{fisman2004tax}. Import tariffs are also the setting closest to ours, because the tax base is the product of quantity and unit value, and imperfect detection then leads to more evasion than if the base could be assessed directly \citep{tonin2014reporting}. In banking, capital requirements depend on the banks' own risk models. Supervisors can, of course, audit these models \citep{colliard2019strategic}, yet banks in Germany have been found to systematically underestimate risk \citep{behn2022limits}. Inspection games and audit games, meanwhile, additionally treat the inspector as a strategic player with limited resources \citep{avenhaus2002inspection,blocki2015audit}, whereas we model an audit rate that the regulator sets in advance and ask when it deters.

\paragraph{Compute governance.}
Compute has been proposed as a lever for AI governance \citep{sastry2024computing}, and thresholds on training compute are already used in regulation \citep{heim2024thresholds}, although it is debated how well they capture risk \citep{hooker2024limitations}. Such rules rely on claims about training compute that have to be verified, for which several technical methods have been proposed \citep{shavit2023does,baker2025verifying}. Other proposals limit compute directly, through a global cap \citep{miotti2023international} or through tradable allowances for the compute used in deployment \citep{bornstein2026ai}. Risk-weighted compute permits bring compute and risk together, as the number of permits depends on both the compute and the risk class of a training run \citep{christoph2025risk}. With this, the evaluation of risk also becomes part of the enforcement problem. Models can strategically underperform on evaluations \citep{van2025ai}, and detecting this is an active area of research \citep{tice2026noise}. A permit scheme therefore has to rely on compute verification and risk evaluation at the same time, and an audit may succeed at one and fail at the other. In the next section, we formalise this problem.

\section{Model}
\label{sec:methods}

In this section, we introduce our model, where a developer who is subject to a risk-weighted compute permit scheme may attempt to conceal compute, risk, or both.

Consider a developer who trains a model under such a scheme. For this run, permits have to be retired, and how many depends on the compute used and on how risky the model is. A compliant developer simply retires what it owes. A developer who wants to save on permits can instead retire fewer and cover this up: the model can be made to look safer than it is, the run can be made to look smaller, or both. The regulator does not see this directly. It audits the run with some probability, and even then the audit may reveal everything, one of the two, or nothing at all. The penalty applies only to the part of the shortfall that is found. A developer who considers cheating therefore weighs the permits saved against the cost of concealment, the chance of being audited, and what an audit is able to find.

The rest of this section turns these ingredients into a model, beginning with the permits owed (Section~\ref{subsec:permit-setting-hiddenness}). Concealment is then treated first for each channel separately (Section~\ref{subsec:component-hiddenness}) and afterwards jointly (Section~\ref{subsec:joint-audit-states}), which is what we need to derive when a developer complies in Section~\ref{sec:deterrence}.

\subsection{Permits and Under-Retirement}
\label{subsec:permit-setting-hiddenness}

Let $c_i>0$ denote the true compute that developer $i$ uses in its training run. The number of permits needed per unit of compute depends on the risk of the run and is given by the true risk multiplier $\lambda_i^T>0$. The \emph{permit liability}, that is, the number of permits the developer has to acquire and retire under the risk-weighted scheme \citep{christoph2025risk}, is the product of the two,
\begin{equation}
q_i^T=\lambda_i^T c_i.
\label{eq:true-liability-general}
\end{equation}
In our model, risk is binary. The multiplier is $1$ for low-risk runs and $\alpha>1$ for high-risk runs. For a truly high-risk run,
\begin{equation}
\lambda_i^T=\alpha,
\qquad
q_i^T=\alpha c_i.
\label{eq:true-liability}
\end{equation}

The permit price $p>0$ is fixed. Compliance would entail that compute and risk are both truthfully reported and that all $q_i^T$ permits are retired. Non-compliance would mean that the number of retired permits $\hat q_i$ stays below this, which we express through the number of withheld permits $\Delta_i$ as
\begin{equation}
\hat q_i=\alpha c_i-\Delta_i,
\qquad
\Delta_i\in[0,\alpha c_i],
\label{eq:permit-underretirement}
\end{equation}
where $\Delta_i=0$ is the case of full compliance. What the developer gains from withholding permits is their price, $p\Delta_i$.

To avoid being detected, a developer may conceal the shortfall through two channels. In the \emph{evaluation channel}, it may use an effort $x_i^E\in\mathbb{R}_+$ to make a high-risk run appear low-risk. In the \emph{compute channel}, it may choose an amount of compute $\ell_i\in[0,c_i]$ to conceal and an effort $x_i^C\in\mathbb{R}_+$ to make the true compute $c_i$ appear as $c_i-\ell_i$. The developer hence chooses two things: how many permits to withhold, given by $\Delta_i$, and how to conceal this, given by $\ell_i$, $x_i^E$ and $x_i^C$. The latter determines how much of the shortfall an audit is likely to uncover.

With probability $\rho\in[0,1]$, which we refer to as the \emph{audit rate}, the regulator audits a run. It may then find the risk multiplier to be $\lambda_i^{\mathrm{audit}}$ and the amount of compute to be $c_i^{\mathrm{audit}}$. Since detection is imperfect \citep{snow2005tax,tonin2014reporting}, we have
\begin{equation}
\lambda_i^{\mathrm{audit}}\in\{1,\alpha\},
\qquad
c_i^{\mathrm{audit}}\in\{c_i-\ell_i,c_i\}.
\end{equation}
The regulator assumes the liability to be
\begin{equation}
q_i^{\mathrm{audit}}
=\lambda_i^{\mathrm{audit}}c_i^{\mathrm{audit}}.
\label{eq:audit-liability}
\end{equation}

Concealing compute or risk from an audit is expensive. For instance, it may require more engineering, coordination within the organisation, or specialised hardware infrastructure. This is important for deterrence, since this cost may eat into the profit from cheating \citep{malik1990avoidance}. We let the \emph{concealment cost} $\kappa_i^{EC}(\ell_i,x_i^E,x_i^C)\geq0$ be the total cost of concealing $\ell_i$ units of compute with efforts $x_i^E$ and $x_i^C$. We do not split it into one part per channel, because both may draw on the same technology, personnel or infrastructure. A developer who is found to have a shortfall of $y>0$ hence pays a penalty $\phi(y)$. Our assumptions are as follows.

\begin{assumption}[Timing, penalties, and concealment costs]
\label{ass:core}
The developer chooses $(\Delta_i,\ell_i,x_i^E,x_i^C)$ before evaluation, metering, and audit outcomes are realised. Conditional on $(\ell_i,x_i^E,x_i^C)$, the concealment cost does not depend on $\Delta_i$. The penalty function $\phi:\mathbb{R}_+\rightarrow\mathbb{R}_+$ is nondecreasing and convex, with $\phi(0)=0$. The concealment cost satisfies $\kappa_i^{EC}(0,0,0)=0$.
\end{assumption}

We have a reason for these assumptions. A convex penalty treats larger shortfalls at least proportionally, which is what allows us to bound the number of withheld permits in Proposition~\ref{prop:deterrence-interval}. The concealment cost arises from making compute or risk disappear, and retiring fewer permits does not add to it, so it does not depend on $\Delta_i$. Regarding timing, all the choices are made before any outcome is known, and hence compliance is a single decision under uncertainty. The developer plans ahead of training what it might declare, what it might conceal and how many permits it might retire, and an audit may or may not follow.

Four further assumptions make the model simpler. There is no penalty without an audit, even if the evaluation itself reports a high risk. Only the missing permits are penalised, and not the act of concealment itself. An audit recovers either all of the concealed compute or none of it. Finally, the regulator commits to an audit rate, and the developer knows this rate beforehand and also knows how likely its concealment is to survive.

\subsection{Hiddenness of Each Channel}
\label{subsec:component-hiddenness}

In this section, for each channel, we derive the probability that the concealment survives an audit. Three things have to be taken into account here, namely whether the attempt to conceal succeeds at all, what the evaluation or metering reports afterwards, and what the audit makes of this report. If evaluation and metering never made mistakes, then concealment would survive exactly when it succeeds and goes undetected.

\paragraph{Evaluation hiddenness.}
Let $\mu_i^E(x_i^E)\in[0,1]$ be the probability that a manipulation using effort $x_i^E$ succeeds, by which we mean that the model behaves like a low-risk one while it is being evaluated. What the evaluation then reports may still differ from this, because evaluations are noisy. If the manipulation fails, the evaluation reports low-risk with probability $\eta_i^E\in[0,1]$, which is an ordinary false negative. If the manipulation succeeds, it reports high-risk with probability $\beta_i^E\in[0,1]$.

An audit can put these results right. However, an audit can also carry errors of its own. Given that an audit takes place, we have the following three probabilities.
\begin{itemize}
\item $d_i^{E,M}(x_i^E)$: the probability that a successful manipulation is detected.
\item $d_i^{E,N}$: an ordinary false negative, if there is one, is corrected.
\item $d_i^{E,P}$: a correct high-risk result is wrongly changed to low-risk. This concerns the case in which the manipulation succeeded and was not detected, but the evaluation still reported high-risk.
\end{itemize}

Whenever we say that an audit detects a manipulation, we mean that it assigns the true multiplier $\alpha$ and disregards the result of the evaluation. The resulting cases relevant to this are in Table~\ref{tab:evaluation-branches} in Appendix~\ref{app:branches}. \emph{Evaluation hiddenness} is the event in which a high-risk run is treated as low-risk after an audit, with probability $H_i^E$. The cases in which this happens are mutually exclusive, and hence their probabilities can be added:
\begin{equation}
\begin{aligned}
H_i^E(x_i^E)
={}&
\mu_i^E\bigl(1-d_i^{E,M}\bigr)\bigl[(1-\beta_i^E)+\beta_i^E d_i^{E,P}\bigr]
\\
&+\bigl(1-\mu_i^E\bigr)\eta_i^E\bigl(1-d_i^{E,N}\bigr).
\end{aligned}
\label{eq:evaluation-hiddenness}
\end{equation}
The first term is the probability that a successful manipulation survives an audit, and the second term is the probability that an ordinary false negative does.

\paragraph{Compute hiddenness.}
We define the compute channel analogously, except that the probabilities may also depend on the amount $\ell_i$, since concealing a large amount of compute might be harder than concealing a smaller amount. For $\ell_i>0$, let $\mu_i^C(\ell_i,x_i^C)\in[0,1]$ be the probability that the concealment succeeds, by which we mean that the run appears to use only $c_i-\ell_i$ units of compute while it is being metered. If the concealment fails, let $\eta_i^C(\ell_i)\in[0,1]$ be the probability that metering nevertheless undercounts the compute by at least $\ell_i$, in which case we take the recorded compute to be $c_i-\ell_i$. If the concealment succeeds, let $\beta_i^C(\ell_i)\in[0,1]$ be the probability that metering nevertheless reports the full compute $c_i$.

Conditional on an audit, let $d_i^{C,M}(\ell_i,x_i^C)$ be the probability that a successful concealment is detected, let $d_i^{C,N}(\ell_i)$ be the probability that an ordinary undercount is corrected, given that one occurred, and let $d_i^{C,P}(\ell_i)$ be the probability that a report of the full compute is wrongly reversed to $c_i-\ell_i$, given that the concealment succeeded, was not detected, and metering still reported $c_i$. Like before, detection takes priority, so an audit restores $c_i$ whenever the concealment is detected. Table~\ref{tab:compute-branches} in Appendix~\ref{app:branches} lists all cases.

\emph{Compute hiddenness} is the event in which the compute found in an audit is still $c_i-\ell_i$, with probability $H_i^C$. For $\ell_i>0$,
\begin{equation}
\begin{aligned}
H_i^C(\ell_i,x_i^C)
={}&
\mu_i^C\bigl(1-d_i^{C,M}\bigr)\bigl[(1-\beta_i^C)+\beta_i^C d_i^{C,P}\bigr]
\\
&+\bigl(1-\mu_i^C\bigr)\eta_i^C\bigl(1-d_i^{C,N}\bigr),
\end{aligned}
\label{eq:compute-hiddenness}
\end{equation}
where the two terms have the same interpretation as in Equation~\eqref{eq:evaluation-hiddenness}. Both $H_i^E$ and $H_i^C$ are conditional on an audit taking place. We define them in this way to separate how well audits work from how often they occur, so the audit rate $\rho$ enters only in the expected penalty in Section~\ref{sec:deterrence}. We further impose the boundary conditions
\begin{equation}
\begin{aligned}
\mu_i^E(0)&=0,
& \mu_i^C(\ell_i,0)&=0,
\\
\mu_i^C(0,x_i^C)&=0,
& H_i^C(0,x_i^C)&=0.
\end{aligned}
\label{eq:hiddenness-boundaries}
\end{equation}
The first two state that manipulation or concealment cannot succeed without effort. The last two state that nothing is concealed, and nothing remains hidden, when $\ell_i=0$. Hiddenness can still be positive at zero effort because of the ordinary errors above. We also do not assume that $H_i^E$ and $H_i^C$ increase with effort, since more effort may make concealment more likely to succeed but also easier to detect.

\subsection{Audit States and Hidden Liability}
\label{subsec:joint-audit-states}

We now consider both channels together. The probabilities $H_i^E$ and $H_i^C$ do not determine how often both channels stay hidden at the same time. For instance, an audit team that detects one form of concealment may examine the other more closely, whereas a team that spends most of its time on one may overlook the other. We therefore do not assume independence and instead define the \emph{joint hiddenness} $J_i(\ell_i,x_i^E,x_i^C)$ as the probability, conditional on an audit, that evaluation and compute both stay hidden.
We assume that $H_i^E$, $H_i^C$ and $J_i$ depend on $(\ell_i,x_i^E,x_i^C)$ but not on $\Delta_i$, and we omit their arguments when there is no ambiguity. For given marginals, $J_i$ can take any value within the Fr\'echet--Hoeffding bounds \citep{frechet1951tableaux}
\begin{equation}
\max\{0,H_i^E+H_i^C-1\}
\leq J_i
\leq
\min\{H_i^E,H_i^C\}.
\label{eq:joint-hiddenness-bounds}
\end{equation}

An audit can thus end in one of four states, which we denote by
\begin{equation}
\mathcal{S}=\{00,E,C,EC\}.
\end{equation}
In state $00$, the audit recovers both compute and risk. In states $E$ and $C$, only the evaluation or only the compute stays hidden, respectively, and in state $EC$ both do. For each $s\in\mathcal{S}$, let $P_i^s$ be the probability of state $s$ conditional on an audit, and let $q_i^{\mathrm{audit},s}$ be the liability that the regulator finds in that state. We define the \emph{hidden liability} as
\begin{equation}
\delta_i^s=q_i^T-q_i^{\mathrm{audit},s},
\label{eq:state-gap-definition}
\end{equation}
which is the part of the true liability that the audit does not recover. Table~\ref{tab:audit-states} lists these quantities for each state, where $(z)_+=\max\{z,0\}$.

\begin{table*}[t]
\centering
\begin{tabular}{lcccc}
\toprule
State $s$ &
Conditional probability $P_i^s$ &
$q_i^{\mathrm{audit},s}$ &
Hidden liability $\delta_i^s$ &
Detected shortfall \\
\midrule
$00$ &
$1-H_i^E-H_i^C+J_i$ &
$\alpha c_i$ &
$0$ &
$\Delta_i$
\\
$E$ &
$H_i^E-J_i$ &
$c_i$ &
$(\alpha-1)c_i$ &
$(\Delta_i-\delta_i^E)_+$
\\
$C$ &
$H_i^C-J_i$ &
$\alpha(c_i-\ell_i)$ &
$\alpha\ell_i$ &
$(\Delta_i-\delta_i^C)_+$
\\
$EC$ &
$J_i$ &
$c_i-\ell_i$ &
$(\alpha-1)c_i+\ell_i$ &
$(\Delta_i-\delta_i^{EC})_+$
\\
\bottomrule
\end{tabular}
\caption{The four possible states after an audit of a high-risk training run. For each state $s$, we list its probability conditional on an audit, the liability that the regulator finds, the liability that stays hidden, and the resulting shortfall that is detected when $\Delta_i$ permits are withheld.}
\label{tab:audit-states}
\end{table*}

The four probabilities sum to one, and by Equation~\eqref{eq:joint-hiddenness-bounds} they are nonnegative.

Since the liability is a product, the effects of the two channels cannot simply be added. Instead, the hidden liability decomposes as
\begin{equation}
q_i^T-q_i^{\mathrm{audit}}
=
c_i^{\mathrm{audit}}
\bigl(\alpha-\lambda_i^{\mathrm{audit}}\bigr)
+
\alpha
\bigl(c_i-c_i^{\mathrm{audit}}\bigr).
\label{eq:liability-gap-decomposition}
\end{equation}
The first term applies the difference in multipliers to the compute that the audit does find, and the second values the concealed compute at its true multiplier $\alpha$. Evaluating this in each state gives
\begin{equation}
\begin{aligned}
\delta_i^{00}&=0,
& \delta_i^E&=(\alpha-1)c_i,
\\
\delta_i^C&=\alpha\ell_i,
& \delta_i^{EC}&=(\alpha-1)c_i+\ell_i.
\end{aligned}
\label{eq:single-channel-gaps}
\end{equation}

It follows that
\begin{equation}
\begin{aligned}
\delta_i^{EC}-\delta_i^E&=\ell_i\geq0,
\\
\delta_i^{EC}-\delta_i^C&=(\alpha-1)(c_i-\ell_i)\geq0,
\end{aligned}
\label{eq:hidden-liability-order}
\end{equation}
and hence using both channels hides at least as much as using either one. Which of the two channels hides more on its own depends on the amount of compute concealed, as $\delta_i^E\geq\delta_i^C$ if and only if $\ell_i\leq(\alpha-1)c_i/\alpha$.

Averaging over the four states, the expected hidden liability given an audit is
\begin{equation}
\mathbb{E}[\delta_i^s]
=(\alpha-1)c_iH_i^E+\alpha\ell_iH_i^C-(\alpha-1)\ell_iJ_i.
\label{eq:expected-hidden-liability}
\end{equation}
The first two terms are the contributions of the individual channels, and the last term corrects for the compute that would otherwise be counted in both.

\section{Deterrence}
\label{sec:deterrence}

In this section, we derive the conditions on the audit rate, the penalty and the permit price under which a developer has no incentive to cheat. We first derive the exact condition and a simpler sufficient one, then consider penalties that are capped by law, and lastly discuss how the two channels may depend on each other.

\subsection{Deterrence Conditions}
\label{subsec:developer-deterrence}

In state $s$, the audit compares the liability $q_i^{\mathrm{audit},s}$ with the number of retired permits $\hat q_i$. By Equations~\eqref{eq:permit-underretirement} and \eqref{eq:state-gap-definition}, the detected shortfall is
\begin{equation}
\bigl(q_i^{\mathrm{audit},s}-\hat q_i\bigr)_+
=
\bigl(\Delta_i-\delta_i^s\bigr)_+.
\label{eq:detected-shortfall}
\end{equation}
That is, in state $s$ the developer can withhold up to $\delta_i^s$ permits without any shortfall being detected.

We assume that the developer tries to maximise its expected payoff, to model the worst-case scenario. Compared to compliance, a deviation hence changes this payoff by
\begin{equation}
\Delta U_i
=p\Delta_i-\kappa_i^{EC}-\rho\sum_{s\in\mathcal{S}}P_i^s
\phi\bigl((\Delta_i-\delta_i^s)_+\bigr),
\label{eq:deviation-payoff}
\end{equation}
where the three terms are the savings on permits, the cost of concealment $\kappa_i^{EC}=\kappa_i^{EC}(\ell_i,x_i^E,x_i^C)$, and the expected penalty. The compliant action $(\Delta_i,\ell_i,x_i^E,x_i^C)=(0,0,0,0)$ has a payoff change of zero. Hence, cheating is deterred if and only if $\Delta U_i\leq0$ for every feasible deviation. We begin with a minimal requirement, namely that withholding permits does not pay if an audit always recovers the true liability, that is,
\begin{equation}
\rho\phi(y)\geq py
\qquad
\text{for every }y\in[0,\alpha c_i].
\label{eq:ordinary-deterrence}
\end{equation}
A developer who withholds permits without concealing anything pays at most $\phi(\Delta_i)$ after an audit, and hence gains whenever Equation~\eqref{eq:ordinary-deterrence} is violated. Under this requirement, the following result shows that a developer never gains by withholding more permits than the two channels can hide together. This reduces the set of deviations that have to be checked.

\begin{proposition}[Full hidden-liability interval]
\label{prop:deterrence-interval}
Under Assumption~\ref{ass:core} and Equation~\eqref{eq:ordinary-deterrence}, fix any hiddenness choice $(\ell_i,x_i^E,x_i^C)$. No feasible deviation with $\Delta_i>\delta_i^{EC}(\ell_i)$ is strictly more profitable than the deviation at $\Delta_i=\delta_i^{EC}(\ell_i)$. It is therefore sufficient to evaluate deviations over
\begin{equation}
\Delta_i\in[0,\delta_i^{EC}(\ell_i)].
\end{equation}
\end{proposition}

\begin{proof}
For any $z\geq0$ and $y>0$, convexity of $\phi$ and $\phi(0)=0$ give
\begin{equation}
\phi(z)\leq\frac{z}{z+y}\phi(z+y),
\quad
\phi(y)\leq\frac{y}{z+y}\phi(z+y),
\end{equation}
and adding these inequalities yields
\begin{equation}
\phi(z+y)-\phi(z)\geq\phi(y).
\label{eq:convex-penalty-increment}
\end{equation}
Now consider any feasible deviation $\Delta_i=\delta_i^{EC}+y$ with $y>0$. By Equation~\eqref{eq:hidden-liability-order}, $\delta_i^{EC}-\delta_i^s\geq0$ for every $s\in\mathcal{S}$, so that we may apply Equation~\eqref{eq:convex-penalty-increment} with $z=\delta_i^{EC}-\delta_i^s$ in each state. For the fixed hiddenness choice, the concealment cost is unchanged. Since the state probabilities sum to one, the payoff difference satisfies
\begin{equation}
\begin{gathered}
\Delta U_i(\delta_i^{EC}+y,\ell_i,x_i^E,x_i^C)-\Delta U_i(\delta_i^{EC},\ell_i,x_i^E,x_i^C)
\\
\leq py-\rho\sum_{s\in\mathcal{S}}P_i^s\phi(y)=py-\rho\phi(y)\leq0,
\end{gathered}
\end{equation}
where the final inequality follows from Equation~\eqref{eq:ordinary-deterrence}. Hence no feasible deviation above $\delta_i^{EC}$ is strictly more profitable than the deviation at $\delta_i^{EC}$.
\end{proof}

Proposition~\ref{prop:deterrence-interval} thus limits how far a developer would go. Up to $\delta_i^{EC}$ withheld permits can stay undetected if both channels remain hidden. Any permit withheld beyond this is detected in all four states, and the additional expected penalty is then at least as large as the additional saving.

We can now state the exact condition for deterrence.

\begin{proposition}[Exact deterrence condition]
\label{prop:exact-deterrence}
Under Assumption~\ref{ass:core} and Equation~\eqref{eq:ordinary-deterrence}, the compliant action is weakly optimal if and only if, for every $\ell_i\in[0,c_i]$, $x_i^E,x_i^C\in\mathbb{R}_+$, and $\Delta_i\in[0,\delta_i^{EC}(\ell_i)]$,
\begin{equation}
\rho
\sum_{s\in\mathcal{S}}
P_i^s
\phi\bigl((\Delta_i-\delta_i^s)_+\bigr)
+
\kappa_i^{EC}(\ell_i,x_i^E,x_i^C)
\geq
p\Delta_i.
\label{eq:exact-deterrence}
\end{equation}
\end{proposition}

\begin{proof}
By Equation~\eqref{eq:deviation-payoff}, the compliant action is weakly optimal if and only if
\begin{equation}
\rho
\sum_{s\in\mathcal{S}}
P_i^s
\phi\bigl((\Delta_i-\delta_i^s)_+\bigr)
+
\kappa_i^{EC}(\ell_i,x_i^E,x_i^C)
\geq
p\Delta_i
\end{equation}
for every feasible deviation. Proposition~\ref{prop:deterrence-interval} shows that, for each fixed hiddenness choice, every deviation with
$\Delta_i>\delta_i^{EC}(\ell_i)$ is weakly dominated by the deviation at
$\Delta_i=\delta_i^{EC}(\ell_i)$. It is therefore necessary and sufficient to verify the inequality over
\[
\Delta_i\in[0,\delta_i^{EC}(\ell_i)].
\]
\end{proof}

The left-hand side of Equation~\eqref{eq:exact-deterrence} is the expected penalty plus the cost of concealment, and the right-hand side is the saving on permits. Proposition~\ref{prop:exact-deterrence} therefore states that a developer has no incentive to cheat exactly when cheating costs at least as much as it saves, for every way of concealing and every number of withheld permits. It is generally not enough to check the largest deviation only, or to use an average detection probability, because the expected penalty is defined piecewise in $\Delta_i$. For $0<\Delta_i<\min\{\delta_i^E,\delta_i^C\}$, for example, a shortfall is detected only in state $00$, and the other states contribute only once $\Delta_i$ exceeds their hidden liability.

Verifying the exact condition requires knowledge of the concealment costs and of all four state probabilities, which a regulator is unlikely to have. We therefore derive a sufficient condition that depends only on the probability $P_i^{00}$ that an audit recovers both compute and risk.

\begin{corollary}[Sufficient condition for a regulator]
\label{cor:sufficient-deterrence}
A sufficient condition for weak optimality of the compliant action is
\begin{equation}
\rho
P_i^{00}(\ell_i,x_i^E,x_i^C)
\phi(\Delta_i)
\geq
p\Delta_i
\label{eq:conservative-deterrence}
\end{equation}
for every action covered by Proposition~\ref{prop:exact-deterrence}. If
\begin{equation}
P_i^{00}\geq\underline{P}_i^{00}
\end{equation}
for all of these actions, it is sufficient that
\begin{equation}
\rho\underline{P}_i^{00}\phi(\Delta)
\geq p\Delta
\qquad
\text{for all }\Delta\in[0,\alpha c_i].
\label{eq:bounded-deterrence}
\end{equation}
Since $\phi$ is convex with $\phi(0)=0$, the right derivative $\phi'_+(0)=\lim_{y\downarrow0}\phi(y)/y\in[0,\infty)$ exists, and the marginal condition
\begin{equation}
\rho\underline{P}_i^{00}\phi'_+(0)\geq p
\label{eq:marginal-deterrence}
\end{equation}
is also sufficient.
\end{corollary}

\begin{proof}
The exact deterrence condition in Equation~\eqref{eq:exact-deterrence} contains the nonnegative concealment cost and nonnegative penalties from all four audit states. Since $\delta_i^{00}=0$,
\begin{equation}
\rho
\sum_{s\in\mathcal{S}}
P_i^s
\phi\bigl((\Delta_i-\delta_i^s)_+\bigr)
+
\kappa_i^{EC}
\geq
\rho P_i^{00}\phi(\Delta_i).
\end{equation}
Hence Equation~\eqref{eq:conservative-deterrence} is sufficient for exact deterrence.

If $P_i^{00}\geq\underline{P}_i^{00}$ for all of these actions, then
\begin{equation}
\rho P_i^{00}\phi(\Delta)
\geq
\rho\underline{P}_i^{00}\phi(\Delta).
\end{equation}
Thus Equation~\eqref{eq:bounded-deterrence} implies Equation~\eqref{eq:conservative-deterrence}. Moreover,
$\delta_i^{EC}\leq\alpha c_i$, so the interval in Equation~\eqref{eq:bounded-deterrence} covers all deviations required by Proposition~\ref{prop:exact-deterrence}.

Finally, convexity of $\phi$ and $\phi(0)=0$ imply
\begin{equation}
\phi(\Delta)\geq\phi'_+(0)\Delta.
\end{equation}
Therefore Equation~\eqref{eq:marginal-deterrence} implies
\begin{equation}
\rho\underline{P}_i^{00}\phi(\Delta)
\geq
\rho\underline{P}_i^{00}\phi'_+(0)\Delta
\geq
p\Delta,
\end{equation}
which is Equation~\eqref{eq:bounded-deterrence}.
\end{proof}

Corollary~\ref{cor:sufficient-deterrence} shows that a regulator can deter cheating without knowing how developers conceal, provided that it can guarantee how often an audit recovers both compute and risk. In its simplest form, Equation~\eqref{eq:marginal-deterrence}, the audit rate, this guaranteed probability and the marginal penalty for a small shortfall, multiplied together, must be at least the permit price. The guarantee has to hold for every way of concealing, however, which is demanding. In our numerical settings, a developer who spends enough effort can hide the risk almost surely, so that no positive lower bound exists and the condition certifies no audit rate. Appendix~\ref{app:conservatism} examines what remains if the costs of concealment are taken into account.

A lower bound $\underline{P}_i^{00}$ can be obtained from bounds on the individual channels. Suppose that the regulator can establish
\begin{equation}
H_i^E\leq\overline{H}_i^E,
\qquad
H_i^C\leq\overline{H}_i^C,
\qquad
J_i\geq\underline{J}_i
\end{equation}
for all deviations. If these bounds are jointly feasible, then we may take
\begin{equation}
\underline{P}_i^{00} = \max\left\{ 0,
1-\overline{H}_i^E-\overline{H}_i^C+\underline{J}_i
\right\}.
\label{eq:fully-recovered-lower-bound}
\end{equation}
If this bound is zero, Equations~\eqref{eq:bounded-deterrence} and \eqref{eq:marginal-deterrence} cannot be satisfied for any $p>0$, as there is then no guarantee that an audit ever recovers the full liability.

We now consider the quadratic penalty
\begin{equation}
\phi(\Delta)=a\Delta+b\Delta^2,
\qquad
a,b>0.
\end{equation}
The marginal condition in Equation~\eqref{eq:marginal-deterrence} then becomes $\rho\underline{P}_i^{00}a\geq p$, which some audit rate $\rho\leq1$ satisfies only if $p\leq\underline{P}_i^{00}a$. The parameter $b$ increases the penalty for large shortfalls but has no effect on arbitrarily small ones, and therefore does not appear. We note that cheating may still be deterred when the sufficient condition fails, since the exact condition also accounts for the cost of concealment and for the penalties in the other three states.

\subsection{Capped Penalties}
\label{subsec:capped}

In practice, penalties are often capped by law. Under the EU AI Act, for example, fines on providers of general-purpose AI models cannot exceed 3 percent of their annual worldwide turnover or 15 million Euro, whichever is higher \citep{euaiact2024}. The following result shows that a cap can make deterrence impossible, no matter how often the regulator audits. Whether the cap of the EU AI Act is low enough for this depends on the price of permits, which we do not assess.

\begin{corollary}[Capped penalties]
\label{cor:capped-penalty}
Fix a hiddenness choice with $\ell_i>0$, write $\kappa_i^{EC}$ for its concealment cost, and let
\begin{equation}
m_i=\min\{\delta_i^E,\delta_i^C\}=\min\{(\alpha-1)c_i,\alpha\ell_i\}.
\end{equation}
Let $\phi$ be any nonnegative penalty with $\phi(0)=0$ and $\phi\leq F$ on $[0,\alpha c_i]$ for a cap $F>0$. Parts (i) and (ii) do not need convexity.
\begin{enumerate}
\item[(i)] For every $\Delta_i\in[0,m_i]$, only state $00$ detects a shortfall, so
$\Delta U_i=p\Delta_i-\kappa_i^{EC}-\rho P_i^{00}\phi(\Delta_i)$, and deterrence requires $\rho P_i^{00}\phi(\Delta_i)+\kappa_i^{EC}\geq p\Delta_i$ on this interval.
\item[(ii)] If $P_i^{00}F+\kappa_i^{EC}<p\,m_i$, the deviation $\Delta_i=m_i$ is strictly profitable for every audit rate $\rho\in[0,1]$.
\item[(iii)] Suppose instead that $\phi$ is convex on $[0,\alpha c_i]$ and $\kappa_i^{EC}=0$. Then deterrence of all $\Delta_i\in(0,m_i]$ requires $\rho P_i^{00}F\geq p\alpha c_i$. The linear penalty $\phi(\Delta)=F\Delta/(\alpha c_i)$ on $[0,\alpha c_i]$, the largest convex penalty under the cap on that interval, satisfies Equation~\eqref{eq:marginal-deterrence} if and only if $\rho\underline{P}_i^{00}F\geq p\alpha c_i$.
\end{enumerate}
\end{corollary}

\begin{proof}
(i) From Table~\ref{tab:audit-states}, $\delta_i^E=(\alpha-1)c_i$, $\delta_i^C=\alpha\ell_i$, and $\delta_i^{EC}=(\alpha-1)c_i+\ell_i\geq\max\{\delta_i^E,\delta_i^C\}$ because $\ell_i\leq c_i$. Hence $(\Delta_i-\delta_i^s)_+=0$ for $s\in\{E,C,EC\}$ whenever $\Delta_i\leq m_i$, and Equation~\eqref{eq:deviation-payoff} reduces to the stated expression.
(ii) Since $\phi(m_i)\leq F$ and $\rho\leq1$, $\Delta U_i\geq p\,m_i-\kappa_i^{EC}-P_i^{00}F>0$.
(iii) Convexity and $\phi(0)=0$ give $\phi(\Delta)\leq\bigl(\Delta/(\alpha c_i)\bigr)\phi(\alpha c_i)\leq F\Delta/(\alpha c_i)$ on $[0,\alpha c_i]$. With $\kappa_i^{EC}=0$, part (i) gives $\Delta U_i\geq\Delta_i\bigl(p-\rho P_i^{00}F/(\alpha c_i)\bigr)$, which is positive for every $\Delta_i\in(0,m_i]$ unless $\rho P_i^{00}F\geq p\alpha c_i$. For the linear penalty, $\phi'_+(0)=F/(\alpha c_i)$, so Equation~\eqref{eq:marginal-deterrence} reads $\rho\underline{P}_i^{00}F\geq p\alpha c_i$.
\end{proof}

Corollary~\ref{cor:capped-penalty} can be read as follows. Part (i) states that a developer who withholds no more than either channel hides on its own is detected only if the audit recovers both compute and risk. The most it then has to expect in penalties is the cap $F$ multiplied by the probability $P_i^{00}$ of such an audit. Part (ii) states that if this amount and the cost of concealment together are less than what the developer saves, cheating is profitable even when every run is audited. Part (iii) gives the cap that is needed when concealment is free and the penalty is convex: multiplied by the audit rate and $P_i^{00}$, it must be at least the price $p\alpha c_i$ of all permits owed.

Raising the cap does not always help either. If a developer can conceal in such a way that an audit never recovers both quantities, so that $P_i^{00}=0$, and this costs less than $p\,m_i$, then part (i) shows that withholding $m_i$ permits is profitable at every audit rate and for every penalty with $\phi(0)=0$, however high.

Auditing more often therefore cannot compensate for a low cap if audits rarely recover both quantities and concealment is cheap. The regulator then has to increase $P_i^{00}$ through better evaluations and compute verification, make concealment more costly, or, if $P_i^{00}$ is positive, have the cap raised.

\subsection{Dependence Between the Channels}
\label{subsec:benchmarks-boundaries}

The results above hold for any dependence between the two channels. As a benchmark, we consider the case in which evaluation and compute hiddenness are conditionally independent, given the choices of the developer and an audit. Then,
\begin{equation}
J_i=H_i^EH_i^C,
\end{equation}
and the four state probabilities become
\begin{equation}
\begin{aligned}
P_i^{00}&=(1-H_i^E)(1-H_i^C),
& P_i^E&=H_i^E(1-H_i^C),
\\
P_i^C&=(1-H_i^E)H_i^C,
& P_i^{EC}&=H_i^EH_i^C.
\end{aligned}
\label{eq:independence-benchmark}
\end{equation}
With the bounds on the individual channels from above, this gives
\begin{equation}
P_i^{00}
\geq
(1-\overline{H}_i^E)(1-\overline{H}_i^C),
\end{equation}
which may be used as $\underline{P}_i^{00}$ in Equations~\eqref{eq:bounded-deterrence} and \eqref{eq:marginal-deterrence} if independence can be justified.

Our results do not rely on independence. If nothing is known about the dependence, $\underline{J}_i=0$ is always a valid bound, and Equation~\eqref{eq:fully-recovered-lower-bound} gives
\begin{equation}
\underline{P}_i^{00}=\max\{0,1-\overline{H}_i^E-\overline{H}_i^C\}.
\label{eq:frechet-floor}
\end{equation}
We refer to this as the \emph{worst case}. If $H_i^E$ and $H_i^C$ are known, the lowest possible $J_i$ in Equation~\eqref{eq:joint-hiddenness-bounds} gives the same expression. The regulator is worst off when the two channels are rarely hidden together, for the following reason. With $H_i^E$ and $H_i^C$ given, each channel stays hidden in a fixed share of the audits. If these are largely the same audits, the others recover everything. If they are different audits, most audits miss one of the two, and few recover the full liability. The same holds for the exact condition, since for a convex penalty and $\delta_i^{EC}\leq\delta_i^E+\delta_i^C$, the expected penalty never decreases when $J_i$ increases. In the worst case, full recovery becomes impossible as soon as $H_i^E+H_i^C\geq1$, and if the developer can reach this at a cost below $p\,m_i$, no penalty deters. The resulting bound can be much lower than under independence, and the sufficient condition can therefore hold for each channel separately and fail when both are used.

There is little evidence on which case applies in practice. Aggressive tax reporting and aggressive financial reporting are positively related in one sample \citep{frank2009tax}, whereas in another, tax-aggressive firms are generally less likely to commit accounting fraud \citep{lennox2013tax}. In customs, stricter enforcement against one method of avoiding duties moved much of the avoidance to another \citep{yang2008enforcement}. These studies, however, concern the choice to cheat and not what stays hidden after an audit. We therefore treat the dependence as unknown.

\paragraph{Bounding full recovery in practice.}
To apply Equation~\eqref{eq:frechet-floor}, a regulator does not need to know how developers conceal. It can plant test runs with known manipulation, for example deliberately sandbagged models or runs with under-reported compute, and measure how often its audits recover each quantity. Such tests provide estimates of $\overline{H}_i^E$ and $\overline{H}_i^C$, provided that the planted manipulations are at least as hard to detect as those a developer would choose. This, however, can be difficult, as in one such exercise the auditors could not reliably distinguish models that hid capabilities from benign ones \citep{taylor2025auditing}. If the resulting bound is zero, the regulator has no guarantee from audits alone. If the true probability of full recovery is also low and concealment is cheap, Corollary~\ref{cor:capped-penalty} shows that no audit rate deters when the penalty is capped at a low level.

\section{Experiments}
\label{sec:experiments}

In this section, we evaluate the model through numerical simulations. We conduct two main studies. The first computes how often a regulator must audit to deter a developer who always chooses the most profitable way to cheat (Section~\ref{subsec:minimum-audit-rate}). The second considers developers who act on inaccurate estimates of how well audits work (Section~\ref{subsec:behavioural}). Additional results on the dependence between the channels, the penalty, the quality of audits and the choice of functions are reported in Appendices~\ref{app:hiding-costs} to \ref{app:conservatism}.

\subsection{Minimum Audit Rate}
\label{subsec:minimum-audit-rate}

\paragraph{Setting.}
We consider a developer who uses one unit of compute, with a permit price of one and a risk multiplier of $\alpha=2$, so that two permits are owed. The parameters of both studies are listed in Table~\ref{tab:parameters}. We set all ordinary evaluation and metering errors to zero, so that whatever an audit misses was concealed on purpose. The penalty for a detected shortfall of $\Delta$ permits is
\begin{equation}
\phi(\Delta)=2\Delta+\Delta^2 .
\label{eq:experiment-fine}
\end{equation}
For the probabilities of successful concealment and of its detection, we use
\begin{equation}
\begin{aligned}
\mu^E(x)&=1-e^{-x},
& d^{E,M}(x)&=D\,e^{-x},
\\
\mu^C(\ell,x)&=(1-e^{-x})\Bigl(1-\frac{\ell}{c_i}\Bigr),
& d^{C,M}(\ell,x)&=\frac{D\,\ell/c_i}{1+x},
\end{aligned}
\label{eq:experiment-functions}
\end{equation}
for $\ell>0$, with $\mu^C(0,x)=0$ as in Equation~\eqref{eq:hiddenness-boundaries}. Here, $x$ is the effort in the respective channel, and the detection scale $D\in[0,1]$ is the highest probability with which an audit detects concealment. Detection becomes less likely the more effort the developer spends, even at $D=1$. These functions are not estimated from data, as we are not aware of any such data. We choose them because they are simple and have the properties that we expect of concealment. Without effort, it never succeeds. More effort makes it more likely to succeed and harder to detect, but with diminishing returns, as the first units of effort help the most. Concealing a larger share $\ell/c_i$ of the compute, in turn, is less likely to succeed and easier to detect. The cost of concealment is $\alpha\tilde k_E x^2$ in the evaluation channel and $\alpha\tilde k_C[x^2+(\ell/c_i)^2]$ in the compute channel, where the factor $\alpha$ expresses them relative to the permits owed. We vary the cost parameters $\tilde k_E$ and $\tilde k_C$, where small values correspond to cheap concealment. The quadratic form means that each further unit of effort costs more than the one before. Appendix~\ref{app:ablations} repeats the study with five other choices of functions.

\begin{table}[t]
\centering
\small
\begin{tabular}{@{}llcc@{}}
\toprule
Parameter & Symbol & Study 1 & Study 2 \\
\midrule
Compute & $c_i$ & $1$ & $1$ \\
Permit price & $p$ & $1$ & $1$ \\
Risk multiplier & $\alpha$ & $2$ & $2$ \\
Penalty & $\phi(\Delta)$ & $2\Delta+\Delta^2$ & $2\Delta+\Delta^2$ \\
Audit rate & $\rho$ & computed & $0.7$ \\
Detection scale & $D$ & $0.8$ & -- \\
Concealment cost & $\tilde k_E,\tilde k_C$ & $1/64$ to $1/2$ & $0$ \\
Hiddenness & $H_i^E,H_i^C$ & chosen & $0$ to $1$ \\
Largest estimation error & $w$ & -- & $0.005$ to $0.2$ \\
\bottomrule
\end{tabular}
\caption{Parameters of the two studies. In Study 1, hiddenness follows from the effort that the developer chooses. In Study 2, we set it directly. All values are test cases and not estimates of real developers or audits.}
\label{tab:parameters}
\end{table}

We compare three developers. The first can use only one channel, for which we report the higher of the two single-channel audit rates. The second can use both channels, which are independent given an audit. The third can use both in the worst case for the regulator, $J_i=\max\{0,H_i^E+H_i^C-1\}$, where an audit recovers the full liability as rarely as possible. For each of them, we compute the \emph{minimum audit rate} $\rho^\star$, which is the lowest audit rate at which no form of cheating is profitable. By Proposition~\ref{prop:exact-deterrence}, it is the supremum of
\begin{equation}
\frac{p\Delta_i-\kappa_i^{EC}(\ell_i,x_i^E,x_i^C)}{\sum_{s\in\mathcal{S}}P_i^s\,\phi\bigl((\Delta_i-\delta_i^s)_+\bigr)}
\label{eq:minimum-rate}
\end{equation}
over all choices of the developer for which the numerator is positive, that is, of the ratio of the profit from cheating to the expected penalty given an audit, which is infinite if this penalty is zero. If $\rho^\star$ exceeds one, no audit rate deters. The numerical procedure is described in Appendix~\ref{app:computation}. As the search could miss a better way to cheat, the true rates can only be higher than those we report.

We note that $\rho^\star$ cannot be arbitrarily small even if nothing can be concealed. For a convex penalty with a finite, positive slope at zero, Equation~\eqref{eq:ordinary-deterrence} holds if and only if
\begin{equation}
\rho\geq\frac{p}{\phi'_+(0)},
\label{eq:rate-floor}
\end{equation}
since a convex penalty is mildest per permit for the smallest shortfalls. With Equation~\eqref{eq:experiment-fine}, at least 50 percent of all runs must therefore be audited. This is a consequence of the penalty that we chose, and with $8\Delta$ in place of $2\Delta$, the lower bound would be 12.5 percent.

\begin{figure}[t]
\centering
\includegraphics[width=\columnwidth]{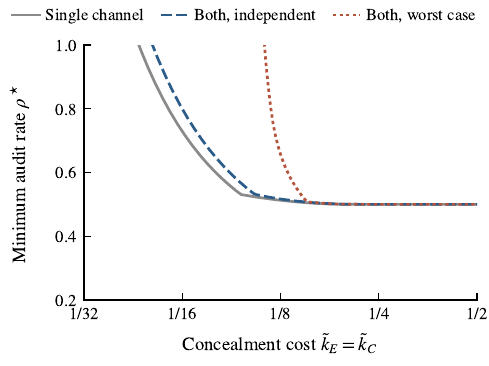}
\caption{Minimum audit rate $\rho^\star$ against the cost of concealment, which is the same in both channels. We compare a developer who can use a single channel (grey, solid) with one who can use both, where the channels are independent (blue, dashed) or in the worst case (red, dotted). Once a curve reaches $1$, no audit rate deters at lower costs.}
\label{fig:minimum-rate}
\end{figure}

\paragraph{Results.}
We first measure the minimum audit rate as a function of the concealment cost, with the same cost in both channels. Figure~\ref{fig:minimum-rate} shows the results. If concealment is very cheap, below a cost of about $1/22$, manipulating the evaluation alone is profitable at every audit rate. If it is expensive, at $1/4$ and above, concealment is not worthwhile, and all three rates equal the lower bound of 50 percent. In between, the three developers differ. At a cost of $1/16$, which we use as our main setting, the most profitable manipulation of the evaluation costs as much as 0.48 permits and saves one. There, an audit rate of 73 percent deters each channel on its own, whereas 80 percent is required when both channels are used and independent. In the worst case, no audit rate deters. At a cost of $1/8$, the three rates are 51, 52 and 66 percent.

Next, we let the two channels have different costs, each between $1/64$ and $1/2$. The minimum audit rate with both channels is never below that with a single one. In $2{,}562$ of the $3{,}721$ cost pairs on our grid, each channel can be deterred on its own. Among these, no audit rate deters the use of both channels in $88$ pairs, or 3.4 percent, under independence and in $1{,}049$ pairs, or 41 percent, in the worst case. Where deterrence remains possible, the required audit rate on this grid increases by up to 18 percentage points under independence and by up to 46 in the worst case. If the two channels are instead hidden together as often as possible, $J_i=\min\{H_i^E,H_i^C\}$, the second channel does not benefit the developer, and the rates are equal for every pair that we computed. The full results are shown in Figure~\ref{fig:maps} in Appendix~\ref{app:hiding-costs}, and Figure~\ref{fig:link} shows how the minimum audit rate changes between these types of dependence.

Lastly, we vary the penalty (Figure~\ref{fig:ablation-fine}) and the quality of audits (Figure~\ref{fig:ablation-audit}) from the main setting, with details in Appendix~\ref{app:ablations}. Better audits, a higher linear penalty and a steep enough cubic penalty each reduce the difference between one and two channels but do not remove it in the ranges we tested. Under independence, a steep enough quadratic penalty or a higher concealment cost removes it. In the worst case, only a higher concealment cost makes deterrence possible, as a developer can otherwise afford enough effort to ensure that an audit never recovers both quantities.

\subsection{Developers With Inaccurate Estimates}
\label{subsec:behavioural}

\paragraph{Setting.}
In the first study, the developer knows the audit rate and the probability that its concealment survives. In practice, developers can only estimate both. We therefore study whether the second channel still reduces compliance when developers act on such estimates. To isolate this effect, we fix the audit rate at $\rho=0.7$, make concealment free, and set the same hiddenness $h=H_i^E=H_i^C$ in both channels, which we vary from zero to one. The remaining parameters are listed in Table~\ref{tab:parameters}.

\begin{figure*}[t]
\centering
\includegraphics[width=\textwidth]{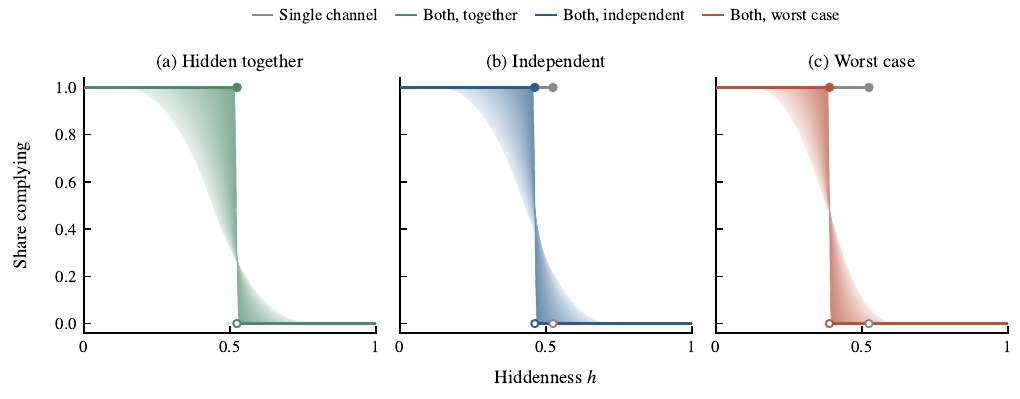}
\caption{Share of developers who comply against the hiddenness $h$ of each channel, where the two channels are (a) hidden together as often as possible, (b) independent, and (c) in the worst case. Lines show developers with exact knowledge who can use a single channel (grey) or both (coloured), which coincide in (a). The shaded areas show developers who can use both channels and act on inaccurate estimates, with the largest error $w$ ranging from $0.005$ (dark) to $0.2$ (pale).}
\label{fig:estimates}
\end{figure*}

Each developer has four options. It can comply, conceal the risk and withhold $\delta_i^E=1$ permit, conceal half of the compute and withhold $\delta_i^C=1$ permit, or do both and withhold $\delta_i^{EC}=1.5$ permits. If only one channel is used, nothing is hidden in the other. By Equation~\eqref{eq:deviation-payoff}, option $r$ changes the expected payoff of the developer by
\begin{equation}
\Delta U_r(h)=p\,\Delta_r-\rho\sum_{s\in\mathcal{S}}P_r^s(h)\,\phi\bigl((\Delta_r-\delta_r^s)_+\bigr),
\label{eq:discrete-gain}
\end{equation}
where $\Delta_r$ is the number of permits withheld under this option, and $P_r^s$ and $\delta_r^s$ are the probability of state $s$ and the liability hidden in it. A developer with exact knowledge cheats whenever the best option has a positive gain. With a single channel, this is the case above
\begin{equation}
h^\star=1-\frac{p\,\delta_i^E}{\rho\,\phi(\delta_i^E)}=0.524 .
\label{eq:binary-hiddenness-threshold}
\end{equation}
A developer with inaccurate estimates follows the same rule, but its estimates of $\rho$, $H_i^E$ and $H_i^C$ each contain an independent error, distributed uniformly on $[-w,w]$, and are then restricted to $[0,1]$. We simulate $200{,}000$ developers for the numbers in the text and $20{,}000$ for each value of $h$ and $w$ in Figure~\ref{fig:estimates}, with errors from a quasi-random sequence, and consider three types of dependence between the channels: hidden together as often as possible, independent, and the worst case.

\paragraph{Results.}
We measure the share of developers who comply as concealment becomes more effective. Figure~\ref{fig:estimates} shows the results. With exact knowledge, developers comply up to a hiddenness of $0.524$ if they can use a single channel. If they can use both, they comply only up to $0.462$ under independence and $0.388$ in the worst case. If the channels are hidden together as often as possible, the threshold remains at $0.524$. If developers could also choose freely how much to conceal and withhold, cheating would pay from a hiddenness of $0.286$ with a single channel, $0.155$ under independence and $0.143$ in the worst case.

With inaccurate estimates, compliance decreases gradually, but the second channel still reduces it. At a hiddenness of $0.5$ and errors of up to $0.15$, 55 percent of developers comply if a single channel can be used. With both, 27 percent comply under independence and 5 percent in the worst case. To see where this decrease comes from, we also consider developers who can conceal through either channel but never through both at once. Of these, 35 percent comply. They have no advantage over developers with a single channel if they know the true values, but the errors in their two estimates differ, and they act on the channel that appears more profitable. Under independence, about 70 percent of the decrease is thus due to having a second option, and the rest to concealing both at once. In the worst case, concealing both at once accounts for the larger part. When the channels are hidden together as often as possible, compliance is also 35 percent.

We observe the same pattern for a different form of imprecision. In Appendix~\ref{app:noisy}, developers know the true values but choose noisily, and are more likely to cheat the more profitable it is (Figure~\ref{fig:noisy}). At a hiddenness of $0.5$, compliance is again lower with two channels than with one under independence and in the worst case, at every noise level we tested.

\section{Limitations}
\label{sec:limitations}

In our work, we study how a risk-weighted permit scheme can be enforced when developers can conceal both compute and risk. We do not ask whether such a scheme is preferable to other forms of regulation, and it is not part of existing law. To derive exact conditions for deterrence, we also kept the model simple. We use a binary risk classification, assume a fixed permit price and do not model trading, through which well-funded developers could accumulate permits. Every run is audited with the same probability and only once, whereas in practice, a regulator could audit some developers more often than others, for example those that have been caught before. We also assume that a penalty is only due after an audit and only for missing permits, so that tampering with an evaluation is not punished in itself. Ordinary errors are part of our model, but we set them to zero in the first study, and we do not consider honest developers who are wrongly found to owe more permits.

Developers also differ from one another in ways that we do not model. Larger developers, for instance, may have more resources to find loopholes and to conceal what they do, and may know more about how audits work. In our model, a developer moreover decides only once and considers only its expected payoff, so that reputation plays no role. In our second study, the number of permits withheld is also fixed for each option. If developers could withhold fewer permits, cheating would be profitable at an even lower hiddenness.

Finally, our parameter values are test cases and not estimates, so the resulting audit rates should not be read as recommendations. To our knowledge, it has not been measured how often real audits recover both the compute and the risk of a training run. Recovering the risk may be particularly difficult, as models can often recognise when they are being evaluated \citep{needham2025evalaware}, and external evaluators often have limited access, information and time \citep{charnock2026access}.

\section{Conclusion}
\label{sec:conclusion}

In this work, we asked how one might enforce a permit scheme in which what a developer owes depends on both compute and risk, when both can be concealed. We modelled developers who behave adversarially and may conceal compute, risk, or both, and a regulator whose audits may fail to recover either. We then proved the exact condition under which no form of cheating pays, a simpler condition based on how often an audit recovers both quantities, and a limit under capped penalties beyond which no audit rate deters.

The main lesson for a regulator is that an audit rate cannot be set one channel at a time. A rate that deters a developer from manipulating evaluations, and that also deters a developer from concealing compute, can still fail against a developer who does both. This matters most when concealment is cheap and when the two channels rarely stay hidden together, since almost every audit then misses one of them.

Joint concealment should therefore be accounted for when audits are designed. This is especially important when penalties are capped. As it becomes easier to conceal compute and risk, we may reach a point where no audit rate is sufficient. Auditing more often does not help then, and audits have to become better at recovering both quantities, or concealment more costly. An important next step is hence to measure how often real audits recover both.

\section*{Code availability}
Our code is available at \url{https://github.com/compute-permits/joint-hiddenness}.

\section*{Use of Generative AI}
We used generative AI tools to find and check sources, and for polishing the text. The authors take full responsibility for the content.

\section*{Acknowledgments}
This work was carried out in the Spring 2026 SAIGE Incubator, run by Safe AI Germany. We thank Vanchhit Sahal for setting up the project repository. Arjhun Swaminathan was funded by Coefficient Giving for part of his time on this work.

\bibliography{references_arxiv}

@misc{christoph2025risk,
  author       = "Christoph, Joel",
  title        = "Risk-Weighted Compute Permit Markets under Imperfect Monitoring",
  year         = 2026,
  howpublished = "SSRN Working Paper 6361077",
  note         = "Accessed: 2026-07-28",
}

@misc{heim2024thresholds,
  author        = "Heim, Lennart and Koessler, Leonie",
  title         = "Training Compute Thresholds: Features and Functions in {AI} Regulation",
  year          = 2024,
  howpublished = "arXiv:2405.10799",
  eprint        = "2405.10799",
  archivePrefix = "arXiv",
}

@misc{sastry2024computing,
  author        = "Sastry, Girish and Heim, Lennart and Belfield, Haydn and Anderljung, Markus and Brundage, Miles and Hazell, Julian and O'Keefe, Cullen and Hadfield, Gillian K. and Ngo, Richard and Pilz, Konstantin and Gor, George and Bluemke, Emma and Shoker, Sarah and Egan, Janet and Trager, Robert F. and Avin, Shahar and Weller, Adrian and Bengio, Yoshua and Coyle, Diane",
  title         = "Computing Power and the Governance of Artificial Intelligence",
  year          = 2024,
  howpublished = "arXiv:2402.08797",
  eprint        = "2402.08797",
  archivePrefix = "arXiv",
}

@article{becker1968crime,
  author  = "Becker, Gary S.",
  title   = "Crime and Punishment: An Economic Approach",
  journal = "Journal of Political Economy",
  volume  = 76,
  number  = 2,
  pages   = "169-217",
  year    = 1968,
}

@article{allingham1972income,
  author  = "Allingham, Michael G. and Sandmo, Agnar",
  title   = "Income Tax Evasion: A Theoretical Analysis",
  journal = "Journal of Public Economics",
  volume  = 1,
  number  = "3-4",
  pages   = "323-338",
  year    = 1972,
}

@article{townsend1979optimal,
  author  = "Townsend, Robert M.",
  title   = "Optimal Contracts and Competitive Markets with Costly State Verification",
  journal = "Journal of Economic Theory",
  volume  = 21,
  number  = 2,
  pages   = "265-293",
  year    = 1979,
}

@article{mookherjee1989optimal,
  author  = "Mookherjee, Dilip and Png, Ivan",
  title   = "Optimal Auditing, Insurance, and Redistribution",
  journal = "The Quarterly Journal of Economics",
  volume  = 104,
  number  = 2,
  pages   = "399-415",
  year    = 1989,
}

@misc{euaiact2024,
  author       = "{European Parliament and Council of the European Union}",
  title        = "Regulation ({EU}) 2024/1689 Laying Down Harmonised Rules on {Artificial Intelligence}",
  year         = 2024,
  howpublished = "\url{https://eur-lex.europa.eu/eli/reg/2024/1689/oj/eng}",
  note         = "Accessed: 2026-07-28",
}

@article{frechet1951tableaux,
  title={Sur les tableaux de corr{\'e}lation dont les marges sont donn{\'e}es},
  author={Fr{\'e}chet, Maurice},
  journal={Ann. Univ. Lyon, 3\textsuperscript{e} s{\'e}rie, Sciences, Sect. A},
  volume={14},
  pages={53--77},
  year={1951}
}

@article{hooker2024limitations,
  title={On the limitations of compute thresholds as a governance strategy},
  author={Hooker, Sara},
  journal={arXiv:2407.05694},
  year={2024}
}

@inproceedings{van2025ai,
  title={{AI} sandbagging: Language models can strategically underperform on evaluations},
  author={van der Weij, Teun and Hofst{\"a}tter, Felix and Jaffe, Oliver and Brown, Samuel and Ward, Francis},
  booktitle={International Conference on Learning Representations},
  volume={2025},
  pages={73152--73189},
  year={2025}
}

@article{tice2026noise,
  title={Noise injection reveals hidden capabilities of sandbagging language models},
  author={Tice, Cameron and Kreer, Philipp and Helm-Burger, Nathan and Shahani, Prithviraj and Ryzhenkov, Fedor and Roger, Fabien and Neo, Clement and Haimes, Jacob and Hofst{\"a}tter, Felix and van der Weij, Teun},
  journal={Advances in Neural Information Processing Systems},
  volume={38},
  year={2025},
  doi={10.52202/085713-3922}
}

@article{shavit2023does,
  title={What does it take to catch a {Chinchilla}? Verifying rules on large-scale neural network training via compute monitoring},
  author={Shavit, Yonadav},
  journal={arXiv:2303.11341},
  year={2023}
}

@article{mckelvey1995quantal,
  title={Quantal response equilibria for normal form games},
  author={McKelvey, Richard D and Palfrey, Thomas R},
  journal={Games and Economic Behavior},
  volume={10},
  number={1},
  pages={6--38},
  year={1995},
  publisher={Elsevier}
}

@article{border1987samurai,
  title={Samurai accountant: A theory of auditing and plunder},
  author={Border, Kim C and Sobel, Joel},
  journal={The Review of Economic Studies},
  volume={54},
  number={4},
  pages={525--540},
  year={1987},
  publisher={Wiley-Blackwell}
}

@article{cramton2002tradeable,
  title={Tradeable carbon permit auctions: How and why to auction not grandfather},
  author={Cramton, Peter and Kerr, Suzi},
  journal={Energy Policy},
  volume={30},
  number={4},
  pages={333--345},
  year={2002},
  publisher={Elsevier}
}

@article{malik1990markets,
  author  = "Malik, Arun S.",
  title   = "Markets for pollution control when firms are noncompliant",
  journal = "Journal of Environmental Economics and Management",
  volume  = 18, number = 2, pages = "97--106", year = 1990}

@article{keeler1991noncompliant,
  author  = "Keeler, Andrew G.",
  title   = "Noncompliant firms in transferable discharge permit markets: Some extensions",
  journal = "Journal of Environmental Economics and Management",
  volume  = 21, number = 2, pages = "180--189", year = 1991}

@article{stranlund1999endogenous,
  author  = "Stranlund, John K. and Dhanda, Kanwalroop Kathy",
  title   = "Endogenous monitoring and enforcement of a transferable emissions permit system",
  journal = "Journal of Environmental Economics and Management",
  volume  = 38, number = 3, pages = "267--282", year = 1999}

@article{stranlund2002enforcing,
  author  = "Stranlund, John K. and Ch{\'a}vez, Carlos A. and Field, Barry C.",
  title   = "Enforcing emissions trading programs: Theory, practice, and performance",
  journal = "Policy Studies Journal",
  volume  = 30, number = 3, pages = "343--361", year = 2002}

@article{murphy2006direct,
  author  = "Murphy, James J. and Stranlund, John K.",
  title   = "Direct and market effects of enforcing emissions trading programs: An experimental analysis",
  journal = "Journal of Economic Behavior \& Organization",
  volume  = 61, number = 2, pages = "217--233", year = 2006}

@article{duflo2013truth,
  author  = "Duflo, Esther and Greenstone, Michael and Pande, Rohini and Ryan, Nicholas",
  title   = "Truth-telling by third-party auditors and the response of polluting firms: Experimental evidence from {India}",
  journal = "The Quarterly Journal of Economics",
  volume  = 128, number = 4, pages = "1499--1545", year = 2013}

@article{reinganum1985income,
  author  = "Reinganum, Jennifer F. and Wilde, Louis L.",
  title   = "Income tax compliance in a principal-agent framework",
  journal = "Journal of Public Economics",
  volume  = 26, number = 1, pages = "1--18", year = 1985}

@article{snow2005tax,
  author  = "Snow, Arthur and Warren, Ronald S.",
  title   = "Tax evasion under random audits with uncertain detection",
  journal = "Economics Letters",
  volume  = 88, number = 1, pages = "97--100", year = 2005}

@incollection{avenhaus2002inspection,
  author    = "Avenhaus, Rudolf and von Stengel, Bernhard and Zamir, Shmuel",
  title     = "Inspection games",
  booktitle = "Handbook of Game Theory with Economic Applications",
  volume    = 3, chapter = 51, pages = "1947--1987",
  publisher = "Elsevier", year = 2002}

@article{frank2009tax,
  author  = "Frank, Mary Margaret and Lynch, Luann J. and Rego, Sonja Olhoft",
  title   = "Tax reporting aggressiveness and its relation to aggressive financial reporting",
  journal = "The Accounting Review",
  volume  = 84, number = 2, pages = "467--496", year = 2009}

@article{lennox2013tax,
  author  = "Lennox, Clive and Lisowsky, Petro and Pittman, Jeffrey",
  title   = "Tax aggressiveness and accounting fraud",
  journal = "Journal of Accounting Research",
  volume  = 51, number = 4, pages = "739--778", year = 2013}

@misc{miotti2023international,
  author        = "Miotti, Andrea",
  title         = "An international treaty to implement a global compute cap for advanced artificial intelligence",
  year          = 2023,
  howpublished = "arXiv:2311.10748",
  eprint        = "2311.10748",
  archivePrefix = "arXiv"}

@misc{bornstein2026ai,
  author        = "Bornstein, Marco and Bedi, Amrit Singh",
  title         = "{AI} cap-and-trade: Efficiency incentives for accessibility and sustainability",
  year          = 2026,
  howpublished = "arXiv:2601.19886",
  eprint        = "2601.19886",
  archivePrefix = "arXiv"}

@misc{baker2025verifying,
  author        = "Baker, Mauricio and Kulp, Gabriel and Marks, Oliver and Brundage, Miles and Heim, Lennart",
  title         = "Verifying International Agreements on {AI}: Six Layers of Verification for Rules on Large-Scale {AI} Development and Deployment",
  year          = 2025,
  howpublished = "arXiv:2507.15916",
  eprint        = "2507.15916",
  archivePrefix = "arXiv"}

@article{behn2022limits,
  author  = "Behn, Markus and Haselmann, Rainer and Vig, Vikrant",
  title   = "The Limits of Model-Based Regulation",
  journal = "The Journal of Finance",
  volume  = 77, number = 3, pages = "1635--1684", year = 2022}

@article{blocki2015audit,
  author  = "Blocki, Jeremiah and Christin, Nicolas and Datta, Anupam and Procaccia, Ariel and Sinha, Arunesh",
  title   = "Audit Games with Multiple Defender Resources",
  journal = "Proceedings of the AAAI Conference on Artificial Intelligence",
  volume  = 29, number = 1, year = 2015}

@article{colliard2019strategic,
  author  = "Colliard, Jean-Edouard",
  title   = "Strategic Selection of Risk Models and Bank Capital Regulation",
  journal = "Management Science",
  volume  = 65, number = 6, pages = "2591--2606", year = 2019}

@misc{ec2025gpai,
  author       = "{European Commission}",
  title        = "Commission Guidelines on the scope of the obligations for providers of general-purpose {AI} models established by {Regulation (EU)} 2024/1689 ({AI Act})",
  year         = 2025,
  howpublished = "C(2025) 7719 final, 19 November 2025",
  note         = "\url{https://ec.europa.eu/newsroom/dae/redirection/document/118340}. Accessed: 2026-12-13"}

@article{fisman2004tax,
  author  = "Fisman, Raymond and Wei, Shang-Jin",
  title   = "Tax Rates and Tax Evasion: Evidence from ``{Missing Imports}'' in {China}",
  journal = "Journal of Political Economy",
  volume  = 112, number = 2, pages = "471--496", year = 2004}

@article{malik1990avoidance,
  author  = "Malik, Arun S.",
  title   = "Avoidance, Screening and Optimum Enforcement",
  journal = "The RAND Journal of Economics",
  volume  = 21, number = 3, pages = "341--353", year = 1990}

@article{martinezvazquez2005multiple,
  author  = "Martinez-Vazquez, Jorge and Rider, Mark",
  title   = "Multiple Modes of Tax Evasion: Theory and Evidence",
  journal = "National Tax Journal",
  volume  = 58, number = 1, pages = "51--76", year = 2005}

@misc{rahman2026distributed,
  author        = "Rahman, Robi",
  title         = "Does Distributed Training Undermine Compute Governance?",
  year          = 2026,
  howpublished = "arXiv:2605.29359",
  eprint        = "2605.29359",
  archivePrefix = "arXiv",
  note          = "TAIGR workshop, ICML 2026"}

@misc{taylor2025auditing,
  author        = "Taylor, Jordan and Black, Sid and Bowen, Dillon and Read, Thomas and Golechha, Satvik and Zelenka-Martin, Alex and Makins, Oliver and Kissane, Connor and Ayonrinde, Kola and Merizian, Jacob and Marks, Samuel and Cundy, Chris and Bloom, Joseph",
  title         = "Auditing Games for Sandbagging",
  year          = 2025,
  howpublished = "arXiv:2512.07810",
  eprint        = "2512.07810",
  archivePrefix = "arXiv"}

@article{tonin2014reporting,
  author  = "Tonin, Mirco",
  title   = "Reporting import tariffs (and other taxes)",
  journal = "International Tax and Public Finance",
  volume  = 21, number = 1, pages = "153--173", year = 2014}

@article{yang2008enforcement,
  author  = "Yang, Dean",
  title   = "Can Enforcement Backfire? {Crime} Displacement in the Context of Customs Reform in the {Philippines}",
  journal = "The Review of Economics and Statistics",
  volume  = 90, number = 1, pages = "1--14", year = 2008}

@misc{nyraise2026,
  author       = "{New York State Legislature}",
  title        = "Responsible {AI} Safety and Education ({RAISE}) Act, Chapter 699 of the Laws of 2025, as amended by Chapter 96 of the Laws of 2026",
  year         = 2026,
  howpublished = "\url{https://www.nysenate.gov/legislation/bills/2025/S8828}",
  note         = "Accessed: 2026-12-14"}

@misc{casb53,
  author       = "{California State Legislature}",
  title        = "{Senate Bill 53, Transparency in Frontier Artificial Intelligence Act}",
  year         = 2025,
  howpublished = "\url{https://leginfo.legislature.ca.gov/faces/billNavClient.xhtml?bill_id=202520260SB53}"}

@misc{epoch2025datacenters,
  author       = "{Epoch AI}",
  title        = "Introducing the Frontier Data Centers Hub",
  year         = 2025,
  howpublished = "\url{https://epoch.ai/blog/introducing-the-frontier-data-centers-hub/}",
  note         = "Accessed: 2026-12-14"}

@article{montgomery1972markets,
  author  = "Montgomery, W. David",
  title   = "Markets in Licenses and Efficient Pollution Control Programs",
  journal = "Journal of Economic Theory",
  volume  = 5, number = 3, pages = "395--418", year = 1972}

@article{schmalensee2013so2,
  author  = "Schmalensee, Richard and Stavins, Robert N.",
  title   = "The {SO$_2$} Allowance Trading System: The Ironic History of a Grand Policy Experiment",
  journal = "Journal of Economic Perspectives",
  volume  = 27, number = 1, pages = "103--122", year = 2013}

@misc{ec2026ets,
  author       = "{European Commission}",
  title        = "Monitoring, Reporting and Verification ({EU} Emissions Trading System)",
  year         = 2026,
  howpublished = "\url{https://climate.ec.europa.eu/eu-action/carbon-markets/eu-emissions-trading-system-eu-ets/monitoring-reporting-and-verification_en}",
  note         = "Accessed: 2026-12-14"}

@misc{trout2024liability,
  author       = "Trout, Cristian",
  title        = "Liability and Insurance for Catastrophic Losses: the Nuclear Power Precedent and Lessons for {AI}",
  year         = 2024,
  howpublished = "arXiv:2409.06673"}

@article{mariathasan2014basel,
  author  = "Mariathasan, Mike and Merrouche, Ouarda",
  title   = "The Manipulation of {Basel} Risk-Weights",
  journal = "Journal of Financial Intermediation",
  volume  = 23, number = 3, pages = "300--321", year = 2014}

@misc{needham2025evalaware,
  author       = "Needham, Joe and Edkins, Giles and Pimpale, Govind and Bartsch, Henning and Hobbhahn, Marius",
  title        = "Large Language Models Often Know When They Are Being Evaluated",
  year         = 2025,
  howpublished = "arXiv:2505.23836"}

@misc{charnock2026access,
  author       = "Charnock, Jacob and Tlaie, Alejandro and O'Brien, Kyle and Casper, Stephen and Homewood, Aidan",
  title        = "Expanding External Access To Frontier {AI} Models For Dangerous Capability Evaluations",
  year         = 2026,
  howpublished = "arXiv:2601.11916"}

\onecolumn
\raggedbottom
\appendix

\section{Branches of an Audit}
\label{app:branches}

Tables~\ref{tab:evaluation-branches} and \ref{tab:compute-branches} list every way in which concealment, measurement and audit can combine. Adding the rows in which the liability stays hidden gives Equations~\eqref{eq:evaluation-hiddenness} and \eqref{eq:compute-hiddenness}.

\begin{table}[H]
\centering
\small
\begin{tabular}{llll}
\toprule
Manipulation and evaluation result & Audit & $\lambda_i^{\mathrm{audit}}$ & Probability \\
\midrule
Succeeds, high-risk & manipulation detected & $\alpha$ & $\mu_i^E\beta_i^E d_i^{E,M}$ \\
Succeeds, high-risk & not detected, output not reversed & $\alpha$ & $\mu_i^E\beta_i^E(1-d_i^{E,M})(1-d_i^{E,P})$ \\
Succeeds, high-risk & not detected, output reversed & $1$ & $\mu_i^E\beta_i^E(1-d_i^{E,M})d_i^{E,P}$ \\
Succeeds, low-risk & manipulation detected & $\alpha$ & $\mu_i^E(1-\beta_i^E)d_i^{E,M}$ \\
Succeeds, low-risk & not detected & $1$ & $\mu_i^E(1-\beta_i^E)(1-d_i^{E,M})$ \\
Fails, low-risk (false negative) & recovered & $\alpha$ & $(1-\mu_i^E)\eta_i^E d_i^{E,N}$ \\
Fails, low-risk (false negative) & not recovered & $1$ & $(1-\mu_i^E)\eta_i^E(1-d_i^{E,N})$ \\
Fails, high-risk & nothing to correct & $\alpha$ & $(1-\mu_i^E)(1-\eta_i^E)$ \\
\bottomrule
\end{tabular}
\caption{All branches for the evaluation channel of a truly high-risk run. The evaluation stays hidden in the rows with $\lambda_i^{\mathrm{audit}}=1$. Arguments are suppressed.}
\label{tab:evaluation-branches}
\end{table}

\begin{table}[H]
\centering
\small
\begin{tabular}{llll}
\toprule
Concealment and metering result & Audit & $c_i^{\mathrm{audit}}$ & Probability \\
\midrule
Succeeds, $c_i$ & concealment detected & $c_i$ & $\mu_i^C\beta_i^C d_i^{C,M}$ \\
Succeeds, $c_i$ & not detected, output not reversed & $c_i$ & $\mu_i^C\beta_i^C(1-d_i^{C,M})(1-d_i^{C,P})$ \\
Succeeds, $c_i$ & not detected, output reversed & $c_i-\ell_i$ & $\mu_i^C\beta_i^C(1-d_i^{C,M})d_i^{C,P}$ \\
Succeeds, $c_i-\ell_i$ & concealment detected & $c_i$ & $\mu_i^C(1-\beta_i^C)d_i^{C,M}$ \\
Succeeds, $c_i-\ell_i$ & not detected & $c_i-\ell_i$ & $\mu_i^C(1-\beta_i^C)(1-d_i^{C,M})$ \\
Fails, $c_i-\ell_i$ (undercount) & recovered & $c_i$ & $(1-\mu_i^C)\eta_i^C d_i^{C,N}$ \\
Fails, $c_i-\ell_i$ (undercount) & not recovered & $c_i-\ell_i$ & $(1-\mu_i^C)\eta_i^C(1-d_i^{C,N})$ \\
Fails, $c_i$ & nothing to correct & $c_i$ & $(1-\mu_i^C)(1-\eta_i^C)$ \\
\bottomrule
\end{tabular}
\caption{All branches for the compute channel when $\ell_i>0$. Compute stays hidden in the rows with $c_i^{\mathrm{audit}}=c_i-\ell_i$. Arguments are suppressed.}
\label{tab:compute-branches}
\end{table}

\section{Computing the Minimum Audit Rate}
\label{app:computation}

The minimum audit rate is the largest value of Equation~\eqref{eq:minimum-rate}. For a given choice of concealment $(\ell_i,x_i^E,x_i^C)$ we solve for the best $\Delta_i$ by bisection. We then search over the choices of concealment: a grid of starting points over both efforts (from 0 to at most 8) and $\ell_i\in[0,c_i]$, a local search from the best of them, and a random local search from the best five results. When the dependence between the channels creates a ridge, at $H_i^E+H_i^C=1$ or $H_i^E=H_i^C$, we also search along it. We do not prove that the search always finds the best way to cheat. If it missed a better one, the true minimum audit rate would be higher than the one we report.

\section{More on Concealment Costs}
\label{app:hiding-costs}

\begin{figure}[H]
\centering
\includegraphics[width=0.85\textwidth]{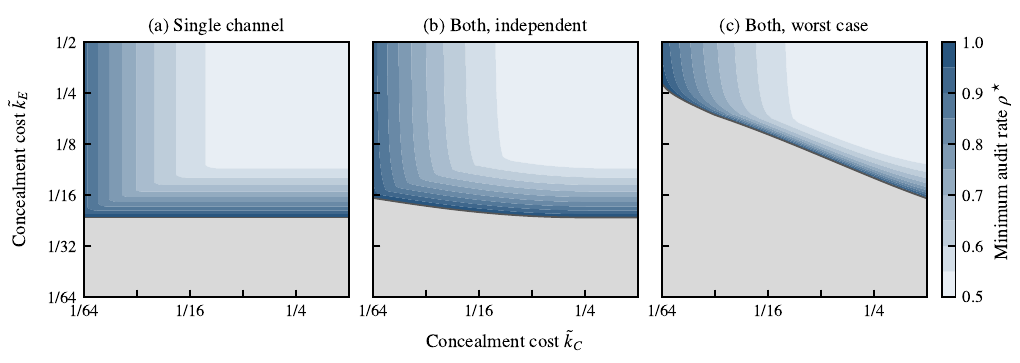}\\[4pt]
\includegraphics[width=0.85\textwidth]{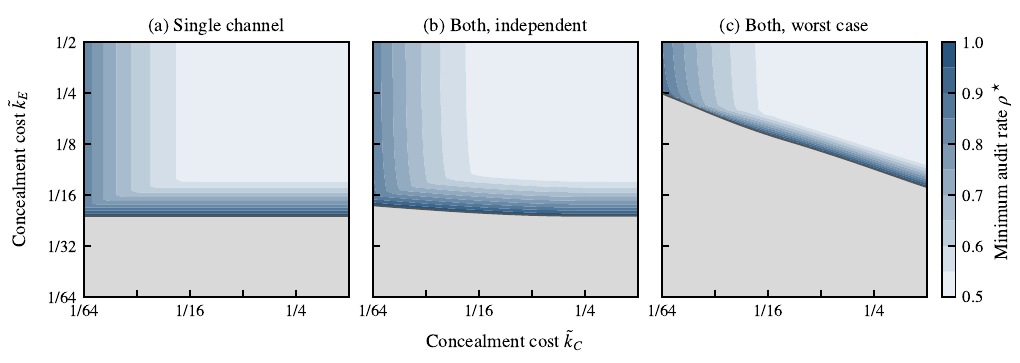}
\caption{Minimum audit rate $\rho^\star$ by pair of concealment costs, for $\alpha=2$ (top) and $\alpha=4$ (bottom). In the grey area auditing every run does not deter. Settings: $D=0.8$, penalty as in Equation~\eqref{eq:experiment-fine}.}
\label{fig:maps}
\end{figure}

\paragraph{Different costs for the two channels.}
In Figure~\ref{fig:minimum-rate}, both channels have the same cost, whereas Figure~\ref{fig:maps} lets the costs differ. The grey area, in which no audit rate deters, grows as the developer moves from one channel to both, and again from independent channels to the worst case. Raising either cost never raises the minimum audit rate. The rate depends more on the cost in the evaluation channel, because a successful manipulation moves the whole run to the low-risk class, whereas concealing compute becomes harder the larger the concealed share is.

With $\alpha=4$, the results are nearly the same. Of $2{,}501$ pairs at which each channel can be deterred on its own, no audit rate deters the use of both in $29$ pairs under independence and in $1{,}031$ in the worst case.

\begin{figure}[H]
\centering
\includegraphics[width=0.42\textwidth]{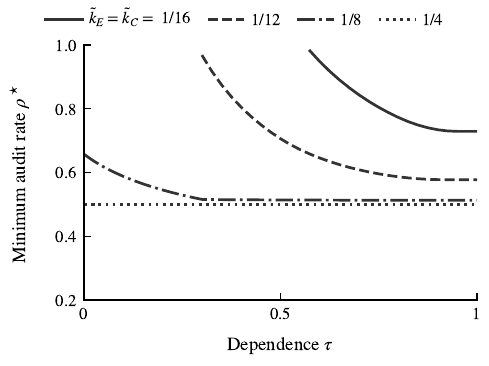}
\caption{Minimum audit rate $\rho^\star$ by the dependence between the channels, from the worst case ($\tau=0$) to hidden together as often as possible ($\tau=1$). Where a line is missing, auditing every run does not deter. Settings: $\alpha=2$, $D=0.8$, penalty as in Equation~\eqref{eq:experiment-fine}.}
\label{fig:link}
\end{figure}

\paragraph{Dependence between the channels.}
As the dependence between the two channels is unknown in practice, Figure~\ref{fig:link} covers the whole range, $J_i=J_i^{-}+\tau(J_i^{+}-J_i^{-})$, between the lowest possible joint hiddenness $J_i^{-}$ and the highest $J_i^{+}$ in Equation~\eqref{eq:joint-hiddenness-bounds}. When concealment is cheap, the dependence is decisive. At a cost of $1/16$, no audit rate deters for $\tau$ up to about $0.56$, 95 percent of runs must be audited at $\tau=0.6$, and 73 percent at $\tau=1$. When concealment is expensive, the dependence hardly matters, and at a cost of $1/4$ the rate is 50 percent throughout. Not knowing the dependence is therefore most problematic for a regulator where concealment is cheap. Independence is not one fixed point on this axis, because the value of $\tau$ that corresponds to it changes with how often each channel stays hidden.

\section{Ablations}
\label{app:ablations}

We now change the penalty, the audits and the risk multiplier, one at a time and then together. Everything else stays at the main setting: $\alpha=2$, $\tilde k_E=\tilde k_C=1/16$, $D=0.8$, and the penalty $2\Delta+\Delta^2$. There, 73 percent of runs must be audited against one channel and 80 percent against both if they are independent. In the worst case, no audit rate deters.

\begin{figure}[H]
\centering
\includegraphics[width=0.88\textwidth]{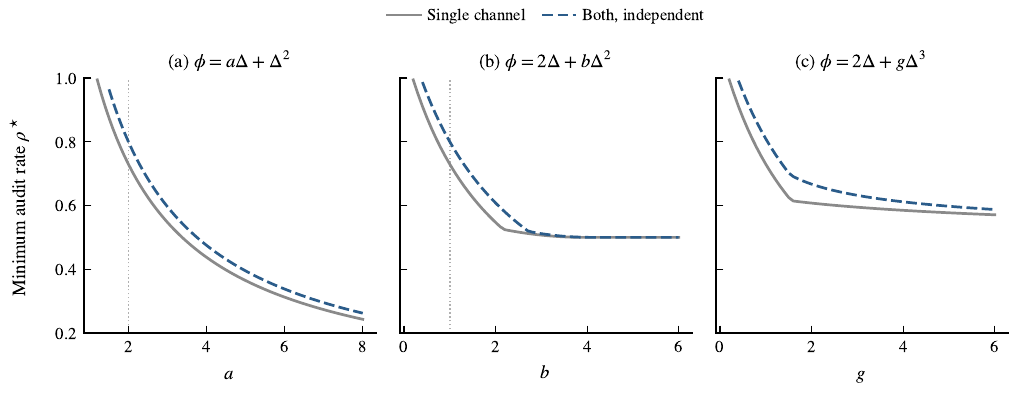}
\caption{Minimum audit rate $\rho^\star$ for three shapes of the penalty, with independent channels. Dotted lines mark the main setting, which panel (c) does not contain. Settings: $\alpha=2$, $\tilde k_E=\tilde k_C=1/16$, $D=0.8$.}
\label{fig:ablation-fine}
\end{figure}

\paragraph{The shape of the penalty.}
Figure~\ref{fig:ablation-fine} shows whether higher penalties remove the need for additional audits. We write the penalty as $\phi(\Delta)=a\Delta+b\Delta^2+g\Delta^3$, where the main setting is $a=2$, $b=1$ and $g=0$. In panel (c), the cubic part replaces the quadratic one, so $b=0$. A larger linear part increases the penalty for every shortfall. It lowers both rates, from 73 and 80 percent at $a=2$ to 24 and 26 percent at $a=8$, but a difference remains. A larger quadratic part mainly increases the penalty for large shortfalls. From $b=4$ on, it removes the difference, as large shortfalls are no longer profitable and small ones are deterred by the lower bound of 50 percent alone. A cubic part also narrows the difference once it is steep enough, but more slowly, and does not remove it in the range we tested. At $g=6$, the rates are still 57 and 59 percent.

\begin{figure}[H]
\centering
\includegraphics[width=0.42\textwidth]{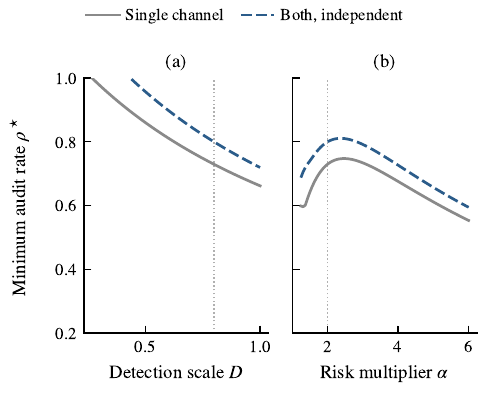}
\caption{Minimum audit rate $\rho^\star$ by (a) detection scale and (b) risk multiplier, with independent channels. Dotted lines mark the main setting. Settings: $\tilde k_E=\tilde k_C=1/16$, penalty as in Equation~\eqref{eq:experiment-fine}, $\alpha=2$ in (a), $D=0.8$ in (b).}
\label{fig:ablation-audit}
\end{figure}

\paragraph{Better audits and riskier runs.}
Panel (a) of Figure~\ref{fig:ablation-audit} varies the quality of audits. At $D=0$, an audit never detects concealment, and higher values of $D$ make detection more likely. At $D=1$ the rates are 66 and 72 percent, so better audits help but a difference of 6 percentage points remains. With weak audits, at $D=0.4$, one channel can still be deterred by auditing 92 percent of runs, while no audit rate deters the use of both. Panel (b) changes the risk multiplier. A higher multiplier raises both what is owed and what concealment costs. The audit rate for a single channel first rises to about 75 percent around $\alpha=2.5$ and then falls. The additional auditing needed for both channels falls slowly, from 7 percentage points at $\alpha=2$ to 5 at $\alpha=4$ and 4 at $\alpha=6$.

\paragraph{The cost of concealment.}
The effect of the concealment cost is shown in Figure~\ref{fig:minimum-rate}. With independent channels, the two rates are practically equal once the cost of concealment reaches about $1/5$ for both channels.

\paragraph{Several changes at once.}
We combined $D$ between $0.2$ and $1$ with a linear part $a$ between $1$ and $8$. In $1{,}091$ of these combinations each channel alone can be deterred. With independent channels, no audit rate deters the use of both in $45$ of them, and in the others, the rate increases by between 1.5 and 11 percentage points. In the worst case, no audit rate deters in any of the $1{,}091$. We then combined better audits ($D$ up to $1$) with steeper linear, quadratic and cubic penalties, for $\alpha=2$ and $\alpha=4$, which gives $72$ settings. In the worst case, no audit rate deters in any of them at a concealment cost of $1/16$, whereas at $1/8$ deterrence is possible in all of them. When concealment is cheap and the dependence is unfavourable, only a higher cost of concealment therefore helped. Once concealment is expensive enough for audits to deter, better audits and steeper penalties help again.

\paragraph{Other functional forms.}
We repeated the computation with five other forms for how effort turns into success, detection and cost: an exponential form for how concealing more compute lowers success, an arctangent form for the success of manipulating an evaluation, a rational form for detection, and cubic and exponential effort costs. The last four change the evaluation channel only. For each we used $18$ settings ($\alpha\in\{2,4\}$, three cost pairs, three types of dependence). The rates change by up to $22$ percentage points, and whether any audit rate deters changes in up to $6$ of $18$ settings. The order never changes: the minimum audit rate is never lower in the worst case than under independence, and never lower under independence than when the channels are hidden together as often as possible.

\section{Noisy Developers}
\label{app:noisy}

In the main text, developers follow the best option according to inaccurate estimates. Here, they know the true values but choose noisily. A developer cheats with probability
\begin{equation}
\Pr(\text{cheat})=\frac{1}{1+\exp\{-\theta\max_r \Delta U_r(h)\}},
\label{eq:logit-choice}
\end{equation}
a logit choice between complying and the most profitable way of cheating \citep{mckelvey1995quantal}. Here, $\Delta U_r(h)$ is the payoff change in Equation~\eqref{eq:discrete-gain}, and a higher $\theta>0$ means a more precise choice. We compare complying with the best option only, because a logit over all four options would lower compliance merely by adding options.

\begin{figure}[H]
\centering
\includegraphics[width=\textwidth]{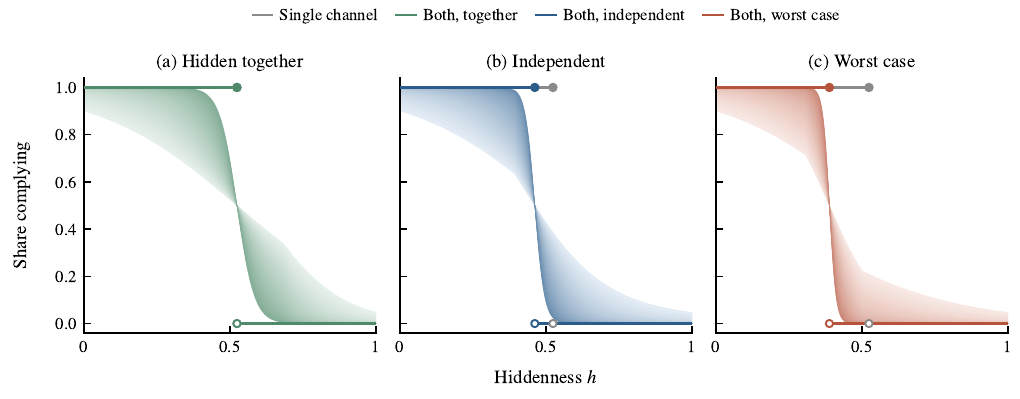}
\caption{Share of developers who comply under noisy choice, by hiddenness $h$. Lines as in Figure~\ref{fig:estimates}. Shading: noisy developers who can use both channels, from precision $\theta=16$ (dark) to $\theta=2$ (pale). Settings: $\rho=0.7$, $\alpha=2$, free concealment.}
\label{fig:noisy}
\end{figure}

Figure~\ref{fig:noisy} shows every $\theta$ from $2$ to $16$. All curves cross at 50 percent where the most profitable way of cheating has a gain of zero, because both options are then equally likely at any precision. At a hiddenness of $0.5$, between 52 and 69 percent comply with one channel, depending on $\theta$. With both, this is between 9 and 43 percent under independence and between 0 and 22 percent in the worst case. At every $\theta$, fewer developers comply when both channels can be hidden. If the channels are hidden together as often as possible, compliance at this point is the same as with one channel.

\section{How Conservative Is the Sufficient Condition?}
\label{app:conservatism}

Corollary~\ref{cor:sufficient-deterrence} requires little information from a regulator, but is conservative in return. As stated, it certifies no audit rate in our settings, because $H_i^E$ approaches one for large efforts, so that the only valid lower bound on $P_i^{00}$ is zero. The same proof also gives a less demanding condition that keeps the concealment cost,
\begin{equation}
\rho P_i^{00}(\ell_i,x_i^E,x_i^C)\phi(\Delta_i)+\kappa_i^{EC}(\ell_i,x_i^E,x_i^C)\geq p\Delta_i,
\label{eq:sufficient-with-cost}
\end{equation}
for every action covered by Proposition~\ref{prop:exact-deterrence}. It requires a regulator to know these costs. We computed the smallest audit rate that satisfies Equation~\eqref{eq:sufficient-with-cost} in $18$ settings, with $\alpha\in\{2,4\}$, the cost pairs $(\tilde k_E,\tilde k_C)$ equal to $(1/16,1/16)$, $(1/32,1/8)$ and $(1/8,1/32)$, and three types of dependence. It certifies none of them, including the $8$ that the exact condition deters. One reason is our concealment function, $\mu^C(\ell,x)=(1-e^{-x})(1-\ell/c_i)$, which stays positive as $\ell\to0$. A developer can then make compute count as hidden while concealing almost nothing. This lowers $P_i^{00}$, the probability of the only state that the condition considers. The exact condition also includes the penalty in state $C$ and is not affected. If the developer must conceal at least a share $\varepsilon$ of its compute, the condition certifies a rate in $0$, $1$ and $2$ settings for $\varepsilon=0.01$, $0.05$ and $0.1$. These $2$ settings have $\alpha=4$ and channels that are hidden together as often as possible, and at $\varepsilon=0.1$ the certified rates are 72 and 80 percent, compared with exact rates of 68 and 64 percent. The other $6$ settings remain uncertified. The condition is therefore useful only if a regulator can bound $P_i^{00}$ over actions that conceal a material amount, and even then it is often too cautious.

\end{document}